\documentclass[aip,jcp,reprint,amsmath,amssymb]{revtex4-2}

\usepackage{bm}
\usepackage{graphicx}
\usepackage{array}[=2016-10-06]
\usepackage{booktabs}
\graphicspath{{figures/}}
\usepackage{tikz}
\usetikzlibrary{calc,arrows.meta,decorations.pathmorphing,patterns,positioning}
\usepackage{pgfplots}
\pgfplotsset{compat=1.17}

\usepackage{placeins}
\usepackage[colorlinks=true,allcolors={blue!60!black}]{hyperref}

\newcommand{\pamsub}[1]{\if\relax\detokenize{#1}\relax\else_{#1}\fi}

\newcommand{\lunit}{\xi}

\newcommand{\monodens}{\rho}

\newcommand{\avail}[1][]{f\pamsub{#1}}

\newcommand{\taun}{\tau_{\mathrm{n}}}

\newcommand{\monodiff}{D}
\newcommand{\nucsize}{x}

\newcommand{\rhoeq}{\rho_{\mathrm{eq}}}

\newcommand{\hydrad}[1][]{R\pamsub{#1}}

\newcommand{\mobgroup}{D_{\lunit}}
\newcommand{\kT}{k_{\mathrm{B}}T}

\newcommand{\kon}{k_{\mathrm{on}}}
\newcommand{\bondE}{E_{\mathrm{b}}}

\newcommand{\bondrange}{r_{\mathrm{b}}}
\newcommand{\valence}{z}
\newcommand{\reactfrac}{\chi}
\newcommand{\mergeff}{p_{\mathrm{m}}}

\newcommand{\contactfn}[1][]{\mathcal{C}\pamsub{#1}}

\newcommand{\feq}{\avail[\mathrm{eq}]}

\newcommand{\gyrrad}[1][]{R_{\mathrm{g}\if\relax\detokenize{#1}\relax\else,#1\fi}}
\newcommand{\princurv}[1][]{c\pamsub{#1}}

\newcommand{\screenlen}[1][]{R_{\mathrm{s}\if\relax\detokenize{#1}\relax\else,#1\fi}}

\newcommand{\stepevents}[1][]{\Delta N_{\mathrm{nuc}\if\relax\detokenize{#1}\relax\else,#1\fi}}

\newcommand{\stepinserts}[1][]{n_{\mathrm{ins}\if\relax\detokenize{#1}\relax\else,#1\fi}}

\newcommand{\czone}[1][]{\Gamma_{\mathrm{c}\if\relax\detokenize{#1}\relax\else,#1\fi}}

\newcommand{\press}{P}

\newcommand{\stickyfrac}{\Phi_{\mathrm{p}}}

\newcommand{\compress}{Z}

\newcommand{\contdens}[1][]{\monodens_{\mathrm{c}\if\relax\detokenize{#1}\relax\else,#1\fi}}
\newcommand{\centcurv}[1][]{u_{\mathrm{c}\if\relax\detokenize{#1}\relax\else,#1\fi}}

\newcommand{\hcdiam}{d_{\mathrm{hc}}}
\newcommand{\virialtwo}{B_{2}}

\newcommand{\molvol}{v_{\mathrm{m}}}
\newcommand{\hcpack}{\eta_{\mathrm{hc}}}
\newcommand{\contactfactor}{\mathcal{Z}}
\newcommand{\curvfrac}[1][]{u_{\mathrm{c}\if\relax\detokenize{#1}\relax\else,#1\fi}}
\newcommand{\contactpoint}{\mathcal{Z}_{0}}
\newcommand{\quadcoef}{\alpha_{\mathrm{q}}}
\newcommand{\transdiff}{D_{\mathrm{t}}}
\newcommand{\rotdiff}[1][]{D_{\mathrm{r}\if\relax\detokenize{#1}\relax\else,#1\fi}}

\newcommand{\hydlayer}{\delta_{\mathrm{h}}}
\newcommand{\patchrad}{R_{\mathrm{p}}}
\newcommand{\aggdens}{\rho_{\mathrm{a}}}
\newcommand{\aggsticky}{\varphi_{\mathrm{s}}}

\newcommand{\testrad}[1][]{a_{\mathrm{t}\if\relax\detokenize{#1}\relax\else,#1\fi}}

\newcommand{\curvvar}[1][]{u_{\mathrm{c}\if\relax\detokenize{#1}\relax\else,#1\fi}}
\newcommand{\hardvol}{v_{\mathrm{hc}}}

{}

{}

\newcommand{\numAtomsHeavy}{\ensuremath{10\,425}}

\newcommand{\numBeads}{\ensuremath{1341}}

\newcommand{\numRadiusGyration}{\ensuremath{5.56}}

\newcommand{\numMolecularVolume}{\ensuremath{179.7}}

\newcommand{\numXi}{\ensuremath{8.860}}

\newcommand{\numXiCubed}{\ensuremath{695.5}}
\newcommand{\numAggregateMassConc}{\ensuremath{354}}

\newcommand{\numStokesDiameterExcess}{\ensuremath{1.6}}

\newcommand{\numZFitRoundedTwentyTwo}{\ensuremath{1.283}}
\newcommand{\numZFitRoundedFifty}{\ensuremath{1.757}}
\newcommand{\numZFitRoundedHundred}{\ensuremath{3.015}}
\newcommand{\numZFitRoundedHundredFifty}{\ensuremath{5.023}}

\newcommand{\numQuadDiffMin}{\ensuremath{-3.0}}
\newcommand{\numQuadDiffMax}{\ensuremath{+3.8}}

\newcommand{\numDiffTrans}{\ensuremath{0.04396}}

\newcommand{\numDiffRotOne}{\ensuremath{6.54}}

\newcommand{\numDiffRotShellRelOne}{\ensuremath{+1.5}}
\newcommand{\numDiffRotTwo}{\ensuremath{8.42}}

\newcommand{\numDiffRotThree}{\ensuremath{11.47}}

\newcommand{\numDiffRotShellRelThree}{\ensuremath{+0.6}}

\newcommand{\numDiffTransShellRel}{\ensuremath{+0.5}}

\newcommand{\numHydrationLayer}{\ensuremath{0.11}}
\newcommand{\numTemperature}{\ensuremath{298.15}}

\newcommand{\numNeglectAxisMin}{\ensuremath{-8.7}}
\newcommand{\numNeglectAxisMax}{\ensuremath{+6.5}}

\newcommand{\numNucleationTimeHours}{\ensuremath{1}}
\newcommand{\numMonomerDiffusivity}{\ensuremath{2.02\times10^{9}}}
\newcommand{\numReducedStokesEinstein}{\ensuremath{1.27\times10^{9}}}
\newcommand{\numPatchRadius}{\ensuremath{1.0}}
\newcommand{\numSiteThreshold}{\ensuremath{2}}
\newcommand{\numBondRange}{\ensuremath{2.0}}
\newcommand{\numSiteCount}{\ensuremath{11}}
\newcommand{\numCandidatePatches}{\ensuremath{1077}}

\newcommand{\numPatchAreaShare}{\ensuremath{18.5}}

\newcommand{\numSitesThresholdLow}{\ensuremath{14}}
\newcommand{\numSitesThresholdHigh}{\ensuremath{4}}
\newcommand{\numSitesOnFc}{\ensuremath{4}}
\newcommand{\numSitesOnFabOne}{\ensuremath{3}}

\newcommand{\numSitesOnFab}{\ensuremath{6}}

\newcommand{\numFrictionZeroSpacingTrans}{\ensuremath{0.04396 \pm 0.00026}}

{}

\newcommand{\numSeededSeedSites}{\ensuremath{44}}

\newcommand{\numSeededSweepTime}{\ensuremath{6.40}}

\newcommand{\numSeededRunsPerCase}{\ensuremath{4}}

\newcommand{\numSeededKon}{\ensuremath{0.310 \pm 0.029}}

\newcommand{\numSeededKg}{\ensuremath{0.113}}
\newcommand{\numSeededDamkohlerMonomer}{\ensuremath{28.2}}
\newcommand{\numSeededDamkohlerUnitProduct}{\ensuremath{0.035}}

\newcommand{\numSeededEncounterTime}{\ensuremath{2.8}}

\newcommand{\numSeededEncounterUnitProductTwentyTwo}{\ensuremath{0.046}}

\newcommand{\numSeededEncounterUnitProductHundred}{\ensuremath{0.010}}

\newcommand{\numSeededFirstATwentyTwoS}{\ensuremath{1.03}}

\newcommand{\numSeededFirstATwentyTwoFirstS}{\ensuremath{0.71}}

\newcommand{\numSeededFirstBHundredS}{\ensuremath{0.868}}

\newcommand{\numSeededContactFHundredS}{\ensuremath{0.285}}

\newcommand{\numSeededTwoBodyATwentyTwoS}{\ensuremath{1.29}}

\newcommand{\numSeededTwoBodyBTwentyTwoS}{\ensuremath{1.25}}

\newcommand{\numSeededTwoBodyFTwentyTwoS}{\ensuremath{0.0176}}

\newcommand{\numSeededFirstSMin}{\ensuremath{0.688}}
\newcommand{\numSeededFirstSMax}{\ensuremath{1.23}}
\newcommand{\numSeededContactSMin}{\ensuremath{1.38}}
\newcommand{\numSeededContactSMax}{\ensuremath{2.41}}
\newcommand{\numSeededTwoBodySMin}{\ensuremath{1.18}}
\newcommand{\numSeededTwoBodySMax}{\ensuremath{1.75}}

\newcommand{\numSeededLastSFirstATwentyTwo}{\ensuremath{1.07}}

{}

\newcommand{\numPairContactWorking}{\ensuremath{117.84 \pm 0.23}}

\newcommand{\numPairContactWorkingSixty}{\ensuremath{119.27 \pm 0.18}}

\newcommand{\numPairSeriesLimit}{\ensuremath{0.74}}

\newcommand{\numPairSeriesOverestimate}{\ensuremath{45}}
\newcommand{\numPairKAbs}{\ensuremath{9.25 \pm 0.22}}

\newcommand{\numPairKAbsOverKD}{\ensuremath{0.750}}

\newcommand{\numPairSeriesOwnLimitOverestimate}{\ensuremath{11}}

\newcommand{\numHsRatioTop}{\ensuremath{2.290 \pm 0.022}}

\newcommand{\numHsPredictionTop}{\ensuremath{2.28}}
\newcommand{\numHsCompressTop}{\ensuremath{2.62}}
\newcommand{\numHsDeficitReaction}{\ensuremath{0.7}}

{}

\newcommand{\numAntibodyReductionDiff}{\ensuremath{-9.2\times10^{-4}}}

\newcommand{\numAntibodyPopMinutes}{\ensuremath{2.9}}

\newcommand{\numAntibodyPopConsumedPercent}{\ensuremath{43}}

\newcommand{\numAntibodyPopBoxNanometres}{\ensuremath{284}}

\newcommand{\numAntibodyPopProductEquivalent}{\ensuremath{2.4\times10^{-9}}}

\newcommand{\numWellMixedSurfaceDeviation}{\ensuremath{4.0\times10^{-6}}}

\newcommand{\numWellMixedWindowMinutes}{\ensuremath{1.2}}

\newcommand{\numWellMixedNucleations}{\ensuremath{98}}
\newcommand{\numWellMixedMergers}{\ensuremath{31}}
\newcommand{\numWellMixedAggregates}{\ensuremath{67}}
\newcommand{\numAntibodyMorphSizeMin}{\ensuremath{4}}
\newcommand{\numAntibodyMorphSizeMax}{\ensuremath{163}}

{}

\newcommand{\numSurfARZeroSe}{\ensuremath{0.0080}}

\newcommand{\numSurfAMinusRMin}{\ensuremath{5.95}}
\newcommand{\numSurfAMinusRMax}{\ensuremath{6.41}}
\newcommand{\numSurfAHalf}{\ensuremath{11.54}}

\newcommand{\numSurfCHalf}{\ensuremath{160.65 \pm 0.78}}

\newcommand{\numSurfKAbsHalf}{\ensuremath{30.3 \pm 1.9}}

\newcommand{\numSurfAZero}{\ensuremath{17.21}}

\newcommand{\numSurfCZero}{\ensuremath{359.4 \pm 1.8}}

\newcommand{\numSurfKAbsZero}{\ensuremath{61.6 \pm 5.6}}

\newcommand{\numSurfADouble}{\ensuremath{28.34}}

\newcommand{\numSurfCDouble}{\ensuremath{949.9 \pm 4.8}}

\newcommand{\numSurfKAbsDouble}{\ensuremath{167 \pm 15}}

\newcommand{\numSurfCClosedOverZero}{\ensuremath{2.3}}

\newcommand{\numSurfTestReactionMaxAbsT}{\ensuremath{1.1}}
\newcommand{\numSurfTestAvailabilityMaxAbsT}{\ensuremath{1.7}}

\newcommand{\numSurfTestRatioReactionMin}{\ensuremath{0.91}}
\newcommand{\numSurfTestRatioReactionMax}{\ensuremath{1.17}}

{}

\newcommand{\numCapEtaThirtyFive}{\ensuremath{0.0925}}

\newcommand{\numCapEtaSeventyFive}{\ensuremath{0.1827}}

\newcommand{\numCapEpsBulkHalfThirtyFive}{\ensuremath{0.054 \pm 0.019}}

\newcommand{\numCapEpsBulkHalfSeventyFive}{\ensuremath{0.143 \pm 0.029}}

\newcommand{\numCapEpsBulkZeroThirtyFive}{\ensuremath{0.042 \pm 0.019}}

\newcommand{\numCapEpsBulkZeroSeventyFive}{\ensuremath{0.107 \pm 0.022}}

\newcommand{\numCapEpsBulkDoubleThirtyFive}{\ensuremath{0.028 \pm 0.012}}

\newcommand{\numCapEpsBulkDoubleSeventyFive}{\ensuremath{0.072 \pm 0.015}}

\newcommand{\numCapSigmaTwo}{\ensuremath{12.28}}

\newcommand{\numCapGZeroFiveHalf}{\ensuremath{2.5}}

\newcommand{\numCapGZeroNinetyFiveHalf}{\ensuremath{8.4}}
\newcommand{\numCapGZeroFiveZero}{\ensuremath{3.1}}

\newcommand{\numCapGZeroNinetyFiveZero}{\ensuremath{8.5}}
\newcommand{\numCapGZeroFiveDouble}{\ensuremath{3.4}}

\newcommand{\numCapGZeroNinetyFiveDouble}{\ensuremath{8.5}}
\newcommand{\numCapKAbsEngineHalf}{\ensuremath{30.0 \pm 1.8}}

\newcommand{\numCapKAbsEngineZero}{\ensuremath{62.2 \pm 3.2}}

\newcommand{\numCapKAbsEngineDouble}{\ensuremath{174 \pm 17}}

\newcommand{\numCapDiluteAgreeKAbs}{\ensuremath{4}}
\newcommand{\numCapFAbsMin}{\ensuremath{0.936}}
\newcommand{\numCapFAbsMax}{\ensuremath{0.985}}
\newcommand{\numCapFIntMin}{\ensuremath{0.836}}
\newcommand{\numCapFIntMax}{\ensuremath{0.885}}

\newcommand{\numCapSensMaxSeventyFive}{\ensuremath{0.024}}

\newcommand{\numCapCommonLocal}{\ensuremath{0.908 \pm 0.019}}

\newcommand{\numCapChiCommonLocal}{\ensuremath{13.4}}

\newcommand{\numCapQOverQZeroMin}{\ensuremath{0.92}}
\newcommand{\numCapQOverQZeroMax}{\ensuremath{1.06}}

\newcommand{\numCapRmBox}{\ensuremath{55.4}}
\newcommand{\numCapPredRadiusMin}{\ensuremath{4}}
\newcommand{\numCapPredRadiusMax}{\ensuremath{30}}
\newcommand{\numCapAntibodyBound}{\ensuremath{2\times10^{-8}}}

\newcommand{\numCapAntibodyMass}{\ensuremath{78}}
{}

\newif\iflinearexact
\linearexacttrue

\newcommand{\numAdvPooled}{\ensuremath{1.052 \pm 0.018}}

\newcommand{\numAdvPooledZ}{\ensuremath{3.0}}
\newcommand{\numAdvPooledPercent}{\ensuremath{5}}

\newcommand{\numAdvChiCommon}{\ensuremath{3.6}}

\newcommand{\numAdvRatioMin}{\ensuremath{1.023}}
\newcommand{\numAdvRatioMax}{\ensuremath{1.089}}
\newcommand{\numAdvTMax}{\ensuremath{2.7}}
\newcommand{\numAdvLawPooled}{\ensuremath{0.956 \pm 0.016}}

\newcommand{\numAdvLawChiCommon}{\ensuremath{18.7}}

\newcommand{\numAdvLawTMin}{\ensuremath{4.0}}

\newcommand{\numAdvLawRatioMin}{\ensuremath{0.890}}
\newcommand{\numAdvLawRatioMax}{\ensuremath{1.043}}
\newcommand{\numAdvPredAbsMin}{\ensuremath{0.932}}
\newcommand{\numAdvPredAbsMax}{\ensuremath{0.998}}

\newcommand{\numAdvRadiusSmall}{\ensuremath{7.7}}

\newcommand{\numAdvRadiusLarge}{\ensuremath{15.4}}

\newcommand{\numAdvEpsMax}{\ensuremath{0.140}}

\newcommand{\numAdvNoMemPooled}{\ensuremath{1.004 \pm 0.017}}

\newcommand{\numAdvCommonFifty}{\ensuremath{1.047 \pm 0.019}}

\newcommand{\numAdvCommonHundred}{\ensuremath{1.059 \pm 0.025}}

\newcommand{\numAdvNoMemThirtyFive}{\ensuremath{0.947 \pm 0.022}}

\newcommand{\numAdvNoMemFifty}{\ensuremath{1.006 \pm 0.019}}

\newcommand{\numAdvNoMemSeventyFive}{\ensuremath{0.998 \pm 0.055}}

\newcommand{\numAdvNoMemHundred}{\ensuremath{0.991 \pm 0.023}}

\newcommand{\numAdvNoMemChiCommon}{\ensuremath{7.4}}

\newcommand{\numAdvNoMemTwelve}{\ensuremath{0.953 \pm 0.020}}

\newcommand{\numAdvCommonThirtyFive}{\ensuremath{0.974 \pm 0.022}}

\newcommand{\numAdvCommonSeventyFive}{\ensuremath{1.069 \pm 0.059}}

\newcommand{\numAdvTwelveSettled}{\ensuremath{0.985 \pm 0.021}}

\newcommand{\numAdvTwelveSettledChi}{\ensuremath{12.2}}

\newcommand{\numCrossRatioMinHundred}{\ensuremath{1.26}}
\newcommand{\numCrossRatioMaxHundred}{\ensuremath{1.41}}

\newcommand{\numEpsQfirstRatioMinFifty}{\ensuremath{0.58}}

\newcommand{\numEpsQfirstRatioMaxHundred}{\ensuremath{0.90}}

\newcommand{\numHLExactMinThirtyFive}{\ensuremath{0.817 \pm 0.020}}

\newcommand{\numHLExactMinFifty}{\ensuremath{0.781 \pm 0.016}}

\newcommand{\numHLExactMinSeventyFive}{\ensuremath{0.681 \pm 0.013}}

\newcommand{\numHLExactMinHundred}{\ensuremath{0.582 \pm 0.006}}

\newcommand{\numHLExactQEndMax}{\ensuremath{0.21}}

\newcommand{\numHLPredFirstQMin}{\ensuremath{0.11}}
\newcommand{\numHLPredFirstQMax}{\ensuremath{0.16}}

{}
\newcommand{\numBTwoRounded}{\ensuremath{2782}}
\newcommand{\numHardCoreDiameterRounded}{\ensuremath{10.99}}
\newcommand{\numStokesDiameterRounded}{\ensuremath{11.16}}
\newcommand{\numZMcDiffHundredRounded}{\ensuremath{2}}
\newcommand{\numReachRatioRounded}{\ensuremath{40}}
\newcommand{\numPairContactWorkingRounded}{\ensuremath{118}}
\newcommand{\numPairContactWorkingSixtyRounded}{\ensuremath{119}}
\newcommand{\numPairKAbsMolarRounded}{\ensuremath{5.6}}
\newcommand{\numSeededKonRounded}{\ensuremath{0.31}}
\newcommand{\numCapHZeroLongThirtyFiveRounded}{\ensuremath{1.04}}
\newcommand{\numCapHZeroLongSeventyFiveRounded}{\ensuremath{1.03}}
\newcommand{\numSurfSThirtyFiveRounded}{\ensuremath{0.96}}
\newcommand{\numSurfSSeventyFiveRounded}{\ensuremath{0.89}}
\newcommand{\numCapPopulationRounded}{\ensuremath{0.9}}
\newcommand{\numHLExactMinThirtyFiveRounded}{\ensuremath{0.82}}
\newcommand{\numHLExactMinHundredRounded}{\ensuremath{0.58}}
\newcommand{\numCapEpsBulkDoubleThirtyFiveRounded}{\ensuremath{0.03}}
\newcommand{\numCapEpsBulkHalfSeventyFiveRounded}{\ensuremath{0.14}}
\newcommand{\numMemExponentRounded}{\ensuremath{1.4}}
\newcommand{\numSurfDilOverSeriesMinRounded}{\ensuremath{0.7}}
\newcommand{\numHsRatioTopRounded}{\ensuremath{2.3}}
\newcommand{\numHsDeficitTopTenRounded}{\ensuremath{5}}
\newcommand{\numPairReactionLimitedFullRounded}{\ensuremath{0.96}}
\newcommand{\numPairReactionLimitedHalfRounded}{\ensuremath{1.02}}
\newcommand{\numPairSeriesThousandRounded}{\ensuremath{0.69}}
\newcommand{\numPairKeffOverDrRounded}{\ensuremath{350}}
\newcommand{\numPairSeriesThreeSixteenRounded}{\ensuremath{0.7}}
\newcommand{\numPairKeffSpreadDrRounded}{\ensuremath{13}}
\newcommand{\numSeededBondProbabilityRounded}{\ensuremath{2.0}}
\newcommand{\numCapCommonLocalRounded}{\ensuremath{0.91}}
\newcommand{\numAdvInnerEightRounded}{\ensuremath{1.00}}
\newcommand{\numAdvInnerTwentyRounded}{\ensuremath{1.07}}
\newcommand{\numNlEightExactRounded}{\ensuremath{1.03}}
\newcommand{\numAdvMeasExpPooledRounded}{\ensuremath{1.04}}
\newcommand{\numCapPredThirtyFiveRFourRounded}{\ensuremath{0.94}}
\newcommand{\numCapPredSeventyFiveRFourRounded}{\ensuremath{0.90}}
{}
\newcommand{\rotdiffmean}{\bar{D}_{\mathrm{r}}}

{}
\newcommand{\caprad}{a}
\newcommand{\ndens}{n}
\newcommand{\nfar}{n_{\mathrm{m}}}
\newcommand{\ncap}{n_{a}}
\newcommand{\rfar}{r_{\mathrm{m}}}
\newcommand{\capflux}{J}
\newcommand{\capcoef}{K_{\mathrm{s}}}
\newcommand{\kabs}{K_{\mathrm{abs}}}
\newcommand{\kdil}{K_{\mathrm{dil}}}
\newcommand{\kcont}{K_{\mathrm{b}}}
\newcommand{\bondk}{k}
\newcommand{\selfratio}{\hat{D}_{\mathrm{s}}}
\newcommand{\HL}{H_{\mathrm{L}}}
\newcommand{\Hs}{H}
\newcommand{\memres}{\varepsilon_{\mathrm{m}}}
\newcommand{\memresbulk}{\varepsilon_{\mathrm{m}}^{\infty}}
\newcommand{\zonefac}{\Theta}

\newcommand{\kr}{\kappa^{\mathrm{r}}}
\newcommand{\ka}{\kappa^{\mathrm{a}}}

\newcommand{\zonew}{w}
\newcommand{\zonek}{k_{\mathrm{z}}}
\newcommand{\gfree}{g_{0}}
\newcommand{\dftpack}{\eta_{\mathrm{b}}}
\newcommand{\dmayer}{d_{2}}

\newcommand{\Jloc}{J_{\mathrm{loc}}}
\newcommand{\Jcorr}{J_{\mathrm{corr}}}

{}
\newcommand{\figorpending}[2][\linewidth]{\IfFileExists{figures/#2.pdf}{\includegraphics[width=#1]{#2}}{\fbox{\parbox[c][0.4\linewidth][c]{0.9\linewidth}{\centering\textsf{[figure \texttt{\detokenize{#2}}: not yet drawn]}}}}}

\begin{document}

\title{Protein aggregation as a free-boundary problem. II. Parameters from a molecular structure and comparison with particle simulation of an antibody}

\author{Pouria A. Mistani}
\email{pouria@examorphic.com}
\affiliation{Examorphic, Inc., Los Gatos, California 95032, United States}

\begin{abstract}
Parameters of protein aggregation models are often fitted to kinetic data, which can hide errors of the approximations. In the model of paper~I, aggregates have moving boundaries, grow at a rate proportional to the density of monomers in contact with them, and merge according to the theory of Collins and Kimball. Here we determine those parameters that follow from the atomic structure of the antibody NISTmAb and compare the model with particle simulations of a rigid hard body with sticky sites, without charges or hydrodynamic interactions. The equation of state, contact density, and diffusion coefficients follow from the structure, whereas the association rate of two antibodies depends strongly on the assumed sites and bond range. Collins--Kimball theory overestimates this rate by up to $\numPairSeriesOverestimate$\%, since an antibody reacts only at a few sites. The growth law is also inaccurate for transport-limited growth of aggregates of molecular size. We therefore derive a law for capture by a small fixed sphere in a crowded solution. The transport to the sphere is collective and not slowed down by the reduced self-diffusion of the molecules. However, the flux is lower than at a sharp boundary because the molecules are captured over a finite zone and possibly because the fluid relaxes slowly. The law reproduces the dependence of the flux on sphere size and bond probability, but predictions made before the simulations are about $\numAdvPooledPercent$\% too low. Quantitative predictions require better knowledge of the binding sites and aggregate shape, whose uncertainties are much larger.
\end{abstract}
{}

\maketitle

\section{Introduction}\label{sec:intro}

The growth of a crystal, a cluster, or a protein aggregate from solution depends on the rate at which its surface captures molecules. In dilute solutions this rate is given by the theory of diffusion-influenced reactions,\cite{smoluchowski1918versuch,collins1949diffusion,berg1977physics} in which the molecules diffuse independently of each other and the resistances of diffusion and reaction are added. The situation is more complicated in concentrated solutions. The flux is driven by the gradient of the osmotic pressure, which increases faster than the density, the excluded volume raises the density in contact with the surface above that of the adjacent solution, and the motion of each molecule is hindered by its neighbors. For hard spheres and a perfectly absorbing sphere, Dorsaz \emph{et al.} found that the rate is given by the Smoluchowski expression multiplied by the compressibility factor of the solution if the absorbing sphere is large compared with the others.\cite{dorsaz2010diffusion} In the case of a protein aggregate, however, the reaction rate at the surface is finite, the molecules can bond only at a few sites, and at early stages the aggregate is not much larger than a molecule.

An important example is the aggregation of monoclonal antibodies, which is one of the main difficulties in the development of highly concentrated formulations for subcutaneous delivery.\cite{shire2004challenges} The aggregates form by nucleation, grow by the addition of monomers, and merge with each other.\cite{roberts2007nonnative} In the companion paper,\cite{PaperI} referred to as paper~I in the following, these processes are described as a free-boundary problem. The monomers are represented by the density field of a fluid of hard bodies and the aggregates by regions with moving boundaries. An aggregate grows at a rate that is proportional to the density of the monomers in contact with its surface, and two aggregates merge when sites on their surfaces bond.

The parameters of this model include the size of the molecule, the equation of state of the solution, the diffusion coefficients, the number and range of the sticky sites, and the rate at which two sites bond, as well as quantities that the structure of a single molecule does not provide, such as the nucleation time and the bond strength. Parameters of this kind are often fitted to measured aggregation kinetics, but agreement with the same kinetics is then of limited value as a test of the model, because the fitted parameters can compensate for the errors of its approximations. Here we instead determine as many parameters as possible from the atomic structure of one antibody, and we test the model by comparing it with particle simulations of the same molecule. The simulations make the same assumptions about the interactions of the molecules, but they follow every molecule and are free of the approximations of the continuum description. The antibody is NISTmAb, a reference material of the National Institute of Standards and Technology (NIST) for which an atomic model has been published.\cite{Gallagher2021,Bergonzo2021}

In the particle simulations the antibody is represented by a rigid body with a hard core and sticky sites, and charges and hydrodynamic interactions (HI) between the molecules are neglected. The results therefore describe the effects of excluded volume, of the shape of the molecule, and of the positions of its sites. The electrostatic interactions of NISTmAb are the subject of a later paper of this series.

The paper is organized as follows. In Sec.~\ref{sec:particlemodel} we describe the particle model, and in Sec.~\ref{sec:parameters} we determine the parameters of the continuum model and discuss which of them depend on additional assumptions. Section~\ref{sec:capture} deals with the capture of molecules by a small spherical seed in a crowded solution, for which we derive a capture law that goes beyond the growth law of paper~I. In Sec.~\ref{sec:comparison} the predictions are compared with particle simulations of increasing complexity, from hard spheres at a reactive surface and the association of two antibodies to the uptake of antibodies by growing and fixed seeds. We then examine how the uptake depends on the size of the aggregate and on the concentration (Sec.~\ref{sec:dependence}) and present simulations of a population of aggregates at the diffusion coefficient of the antibody (Sec.~\ref{sec:implications}). Finally, we discuss the implications of the results and their range of validity (Sec.~\ref{sec:discussion}) and summarize our conclusions (Sec.~\ref{sec:conclusions}).
{}

\section{Particle model}\label{sec:particlemodel}

\begin{figure*}[!htbp]
\centering
\figorpending{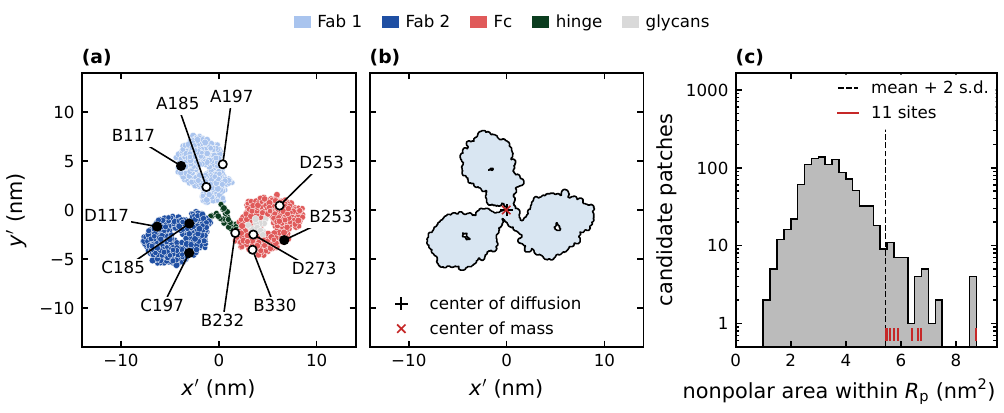}
\caption{\label{fig::molecule}NISTmAb seen along the axis of $\rotdiff[1]$, with $x'$ and $y'$ along the axes of $\rotdiff[3]$ and $\rotdiff[2]$. (a)~The residue spheres, colored by domain, and the \numSiteCount{} sites, labeled by chain and residue. Filled markers are on the near side. (b)~The projected hydrated surface, whose inner curves enclose lines of sight that meet no atom. (c)~The scores of the \numCandidatePatches{} candidate patches, the threshold and the sites (ticks).}
\end{figure*}

We represent an antibody by a rigid body with a hard core and a number of sticky sites on its surface [Fig.~\ref{fig::molecule}(a)]. For the structure we use the published atomic model of NISTmAb (NIST reference material 8671),\cite{Gallagher2021,Bergonzo2021} from which the C-terminal lysine residues (Lys~450) of the two heavy chains were removed. It then contains \numAtomsHeavy{} heavy atoms and has a radius of gyration of $\numRadiusGyration$~nm, and the arrangement of the two Fab domains and the Fc domain is kept fixed. The hard core is the union of \numBeads{} spheres, one for each amino acid residue and each sugar residue of the two glycans. Each sphere is centered at the centroid of the heavy atoms of the residue and has the volume of the residue.\cite{Perkins1986} The molecules interact only through their hard cores and the bonds between their sites.

The molecules undergo Brownian motion with the friction coefficients of the hydrated molecule. To calculate these coefficients, we construct a surface that encloses the heavy atoms with their van der Waals radii,\cite{Bondi1964} increased by a hydration layer with a thickness of $\hydlayer=\numHydrationLayer$~nm [Fig.~\ref{fig::molecule}(b)]. This value was obtained by Aragon and Hahn from a fit to the transport coefficients of small proteins.\cite{Aragon2006} We use a single translational diffusion coefficient $\transdiff$ and three rotational diffusion coefficients $\rotdiff[i]$ about the principal axes of the rotational friction tensor. The coupling between translation and rotation is small and is neglected, as is the anisotropy of the translational friction, for which the diagonal coefficients differ from $\transdiff$ by $\numNeglectAxisMin$\% to $\numNeglectAxisMax$\% (Sec.~S2; here and in the following, sections with a number S1 to S9 refer to the supplementary material).

The sticky sites are nonpolar patches on the surface of the molecule, which we select by a simple rule based on the structure. The rule was fixed before any simulation with many molecules was carried out. For each residue at the surface, a candidate patch is formed by the residues whose sphere centers are within the patch radius $\patchrad=\numPatchRadius$~nm of the center of this residue, and its score is the solvent-accessible area\cite{Lee1971} of the carbon and sulfur atoms of these residues. The patches are selected in the order of decreasing score, provided that their centers are at least $2\patchrad$ away from the centers of all patches selected before. Of these, the patches whose score is more than $\numSiteThreshold$ standard deviations above the mean score of all candidates are taken as sticky sites [Fig.~\ref{fig::molecule}(c)]. Each site is represented by a point on the exposed surface of its residues (Sec.~S3). Two sites on different molecules can bond if their distance is smaller than the bond range $\bondrange=\numBondRange$~nm, which is twice the patch radius, i.e., the distance at which two patches begin to overlap. All bonds are irreversible.

Three types of simulations are carried out with this model. The rate at which two molecules associate through their sites is obtained from Brownian dynamics (BD) simulations with the method of Northrup, Allison, and McCammon\cite{northrup1984brownian} (Sec.~S4). BD simulations of one molecule and a fixed sphere give the rate at which the sphere captures molecules from a dilute solution. For crowded solutions we use dynamic Monte Carlo (MC) simulations of many molecules around a fixed seed, which are performed with the hard-particle MC code of HOOMD-blue\cite{Anderson2016,Anderson2020} (Secs.~S5 and~S7). For small trial moves, as used here, this method approaches BD,\cite{Cichocki1990,Sanz2010} and the time that corresponds to one sweep follows from the distribution of the trial moves of a free molecule. We verified that free molecules diffuse with the prescribed coefficients within the statistical error. In the dynamic MC simulations the rotation is isotropic, with the mean of the three rotational diffusion coefficients. The programs for these computations and for their analysis were written and tested with the assistance of large language models (Claude Opus~5 and 5.5, Claude Sonnet~5.5, and Claude Fable~5, 5.1 and 5.2; Anthropic) under the direction of the author, who reviewed them and is responsible for them.
{}

\section{Parameters from the structure}\label{sec:parameters}

Table~\ref{tab::parameters} lists the parameters of the continuum model, which we divide into three groups. The size of the molecule, the equation of state, the contact density, and the diffusion coefficients follow directly from the structure. For the bond rate and the geometry of the bonds, a rule for the sites and a bond range have to be chosen first. All other parameters have to be obtained by other means.

\begin{table*}[!htbp]
\caption{\label{tab::parameters}Parameters of the model for NISTmAb. The rotational diffusion coefficients refer to the principal axes of the rotational friction tensor. The values in units of $\lunit^{2}/\taun$ are given for a nucleation time of $\numNucleationTimeHours$~h, which is an input.}
\begin{ruledtabular}
\begin{tabular}{@{}>{\raggedright\arraybackslash}p{0.12\linewidth}>{\raggedright\arraybackslash}p{0.27\linewidth}>{\raggedright\arraybackslash}p{0.36\linewidth}>{\raggedright\arraybackslash}p{0.21\linewidth}@{}}
Symbol & Parameter & Source & NISTmAb\\
\hline
\multicolumn{4}{@{}l}{\emph{Determined by the structure}}\\
$\lunit$ & Unit of length & Sphere with the $\virialtwo$ of the hard core (Sec.~S1) & $\numXi$~nm\\
$\compress$ & Compressibility factor at 22, 50, 100 and 150~mg/mL & Virial coefficients and excess chemical potential of the hard core, tested by Monte Carlo simulation (Sec.~S1) & $\numZFitRoundedTwentyTwo$, $\numZFitRoundedFifty$, $\numZFitRoundedHundred$, $\numZFitRoundedHundredFifty$\\
$\contactfactor$ & Contact factor at a flat and at a convex surface & Equation of state and curvature, tested by Monte Carlo simulation at hard spheres (Sec.~S1) & Eq.~\eqref{eq::contactform}\\
$\transdiff$, $\monodiff$, $\mobgroup$ & Diffusion coefficient of a monomer, the same in units of $\lunit^{2}/\taun$, and the mobility of paper~I (diffusion coefficient of a sphere of radius $\lunit$ in these units) & Stokes solution around the hydrated surface (Sec.~S2) & $\numDiffTrans$~nm$^{2}$\,ns$^{-1}$, $\numMonomerDiffusivity$, $\numReducedStokesEinstein$\\
$\rotdiff[1]$, $\rotdiff[2]$, $\rotdiff[3]$ & Rotational diffusion coefficients & The same solution (Sec.~S2) & $\numDiffRotOne$, $\numDiffRotTwo$, $\numDiffRotThree$ ($10^{-4}$~ns$^{-1}$)\\
\hline
\multicolumn{4}{@{}l}{\emph{Determined by the structure for a given site rule and bond range}}\\
$\valence$, $\bondrange$ & Number of sticky sites and bond range & Site rule of Sec.~\ref{sec:particlemodel} (Sec.~S3) & $\numSiteCount$ sites, $\numBondRange$~nm\\
$\contactfn$ & Contact functional of two monomers & Integration over the poses of two molecules, for the residue spheres and for the 60 spheres of the Brownian dynamics (Sec.~S4) & $\numPairContactWorking$~nm$^{3}$, $\numPairContactWorkingSixty$~nm$^{3}$\\
$\kon$ & Effective bond rate & Brownian dynamics of two molecules whose sites bond at first contact, through the Collins--Kimball expression (Sec.~\ref{subsec:twomolecules}) & $\numSeededKon$~ns$^{-1}$\\
\hline
\multicolumn{4}{@{}l}{\emph{Not determined by the structure}}\\
$\aggdens$ & Density of protein in an aggregate & Assumption of paper~I & one per $\lunit^{3}$\\
$\aggsticky$ & Fraction of the surface of an aggregate on which sites are free, $\stickyfrac\avail$ & Input: sticky fraction of a monomer times the availability of the sites & --\\
$\taun$ & Nucleation time & Input & --\\
$\nucsize$ & Size of the nucleus & Input & --\\
$\rhoeq$ & Equilibrium density of the monomer & Input & --\\
$\bondE$ & Bond strength & Input & --\\
$\mergeff$ & Merger efficiency & Input & --\\
$\reactfrac$ & Fraction of monomers in the reactive conformation & Input & --\\
\end{tabular}
\end{ruledtabular}
\end{table*}
{}

\subsection{Size, equation of state, and contact density}\label{subsec:size}

We define the size of the antibody by its second virial coefficient $\virialtwo$, which measures the volume from which one molecule excludes another. Integration over the relative positions and orientations of two hard cores gives $\virialtwo=\numBTwoRounded$~nm$^{3}$ (Sec.~S1), and the hard sphere with the same $\virialtwo$ has a diameter of $\hcdiam=\numHardCoreDiameterRounded$~nm. The unit of length of paper~I is the cube root of the volume of this sphere, $\lunit=(\pi/6)^{1/3}\hcdiam=\numXi$~nm. For comparison, a sphere with the translational diffusion coefficient of the antibody has a diameter of $\numStokesDiameterRounded$~nm. The difference is only $\numStokesDiameterExcess$\%, and a single length can thus be used for the second virial coefficient and for the translational diffusion. At higher concentrations, however, the equation of state of the antibody differs from that of the equivalent spheres (Sec.~S1).

We construct the equation of state of the hard cores from their second and third virial coefficients and one volume parameter, which is fitted to the excess chemical potential. This yields a compressibility factor $\compress$ (the ratio of the osmotic pressure to that of an ideal solution) of $\numZFitRoundedTwentyTwo$ at 22~mg/mL and $\numZFitRoundedHundred$ at 100~mg/mL. We also calculated the pressure of the same hard cores directly by MC simulations.\cite{Eppenga1984,Allen2006,deMiguel2006,Anderson2016} The two methods agree very well between 22 and 150~mg/mL, with a largest difference of about $\numZMcDiffHundredRounded$\% at 100~mg/mL.

In paper~I the growth rate of an aggregate is proportional to the density of the molecular centers at contact with its surface.\cite{PaperI} It is higher than the density of the solution by the contact factor $\contactfactor$. At a flat hard wall $\contactfactor=\compress$ according to the wall theorem,\cite{henderson1979exact} which also applies to nonspherical molecules if the contact density is integrated over their orientations.\cite{Harnau2002,Holovko2015} For a surface with the principal curvatures $\princurv[1]$ and $\princurv[2]$, which are positive where the surface is convex, we use
\begin{equation}
\contactfactor=\contactpoint+(\compress-\contactpoint)\left[(1-\quadcoef)\,\frac{\curvfrac[1]+\curvfrac[2]}{2}+\quadcoef\,\curvfrac[1]\curvfrac[2]\right],
\label{eq::contactform}
\end{equation}
where $\curvfrac[i]=1/(1+\hcdiam\princurv[i]/2)$. The coefficient $\quadcoef=2\hcpack(2-\hcpack)/(3-\hcpack^{2})$ is chosen such that Eq.~\eqref{eq::contactform} reproduces the known contact values of hard spheres with the packing fraction $\hcpack$ at a flat wall, at a sphere of the same diameter,\cite{Carnahan1969} and at a point.\cite{Santos2002} For the antibody we use its own compressibility factor and the value $\contactpoint=1/(1-\monodens\hardvol)$ at a point. Here $\monodens$ is the number of molecules in the volume $\lunit^{3}$, and $\hardvol=\molvol/\lunit^{3}$ is the volume of the residue spheres, $\molvol=\numMolecularVolume$~nm$^{3}$, in the same unit. For $\quadcoef$ we use the value of the equivalent spheres, for which $\hcpack=\monodens$. To test this approximation, we calculated the contact factor of antibodies at hard spheres with radii of $\hcdiam/2$, $\hcdiam$, and $2\hcdiam$ by MC simulations at four concentrations. The results agree with Eq.~\eqref{eq::contactform} to within 4\%, with differences between $\numQuadDiffMin$\% and $\numQuadDiffMax$\%. Concave and saddle-shaped surfaces, for which paper~I uses $\curvfrac[i]=1$ where the curvature is negative, have not been tested.

The density of protein inside an aggregate, $\aggdens$, is more difficult to determine. In paper~I it is assumed that an aggregate contains one protein per volume $\lunit^{3}=\numXiCubed$~nm$^{3}$, which corresponds to $\numAggregateMassConc$~mg/mL. The residue spheres of one molecule fill only $\numMolecularVolume$~nm$^{3}$ of this volume, but the equivalent spheres would have to fill it completely, which is impossible for hard spheres. We therefore regard this value as an assumption of the model, which remains untested in this paper.

\subsection{Diffusion coefficients}\label{subsec:friction}

The friction of the molecule was calculated by solving the Stokes equations around the hydrated surface, with extrapolations to an unbounded fluid\cite{Hasimoto1959} and to zero grid spacing (Sec.~S2). For water at $\numTemperature$~K we obtain $\transdiff=\numFrictionZeroSpacingTrans$~nm$^{2}$\,ns$^{-1}$, where the error covers the values obtained with different assumed orders of convergence. As a check, we applied the shell-of-beads model\cite{Carrasco1999,GarciadelaTorre2000} in the formulation of the Hydro program of OpenMD\cite{Drisko2024} to the same surface. The translational diffusion coefficient obtained in this way differs by $\numDiffTransShellRel$\% and the rotational ones by $\numDiffRotShellRelThree$\% to $\numDiffRotShellRelOne$\%.

\subsection{Sites, contact functional, and bond rate}\label{subsec:sites}

The rule for the sites given above selects $\numSiteCount$ sites. One of them is located at the hinge, $\numSitesOnFc$ are on the Fc domain, and $\numSitesOnFab$ form $\numSitesOnFabOne$ pairs on the two Fab domains. Their number depends on the threshold of the rule, and we obtain $\numSitesThresholdLow$ or $\numSitesThresholdHigh$ sites if the threshold is lowered or raised, respectively, by half a standard deviation. To examine whether such patches can also arise by chance, we interchanged the accessible areas of the surface residues at random. The score of the hinge patch, which is the highest of all patches, exceeds the 95th percentile of the highest scores obtained in this way. This is not the case, however, for patch radii of 0.7 and 1.5~nm (Sec.~S3). Furthermore, the accessibility of the sites varies strongly. When two molecules touch, the most exposed site is within reach of the same site on the other molecule about $\numReachRatioRounded$ times as often as the least exposed one.

The geometry of the bonds enters the model through the contact functional $\contactfn$, which has the dimension of a volume. It is defined as the number of site pairs within the bond range, integrated over all relative positions and orientations of two molecules without overlap of their hard cores.\cite{PaperI} If the sites of a pair within the bond range bond at the rate $\kon$ and this reaction is slow, the rate coefficient for the association of two molecules is $\kon\contactfn$. We obtain $\contactfn=\numPairContactWorkingRounded$~nm$^{3}$ for the residue spheres and $\numPairContactWorkingSixtyRounded$~nm$^{3}$ for a coarser set of 60 spheres with the same $\virialtwo$, which represents the hard core in the BD simulations of two molecules.

The rate $\kon$ at which two sites bond once they are within the bond range is unknown. We therefore consider the limiting case in which they bond at first contact. In our particle model this yields the highest association rate for given sites, bond range, and friction coefficients. From the BD simulations we obtain the rate coefficient $\kcont=\numPairKAbs$~nm$^{3}$\,ns$^{-1}$, or $\numPairKAbsMolarRounded\times10^{9}$~M$^{-1}$\,s$^{-1}$, which is $\numPairKAbsOverKD$ times the Smoluchowski rate of two spheres of the size of the antibody. The model of paper~I requires a finite bond rate, for which we use the effective value $\kon=\numSeededKonRounded$~ns$^{-1}$ that yields $\kcont$ in the Collins--Kimball expression. This value should not be interpreted as the rate of an elementary reaction, as we show in Sec.~\ref{subsec:twomolecules}. Like the contact functional, it depends on the choice of the sites and on the bond range, and these two parameters are the least certain of those determined here.

Paper~I also uses the sticky fraction $\stickyfrac$, i.e., the fraction of the surface of a monomer that is covered with sites. It has no direct counterpart in our particle model, in which the sites are points. The residues of the $\numSiteCount$ patches cover $\numPatchAreaShare$\% of the accessible area, but this value should not be used for $\stickyfrac$, because two molecules bond only where two site points are within the bond range. We therefore treat $\stickyfrac$ as an input. On the seeds considered below, the site points have the areal density that a completely covered surface has in paper~I, which corresponds to $\stickyfrac=1$.

\subsection{Remaining parameters}\label{subsec:kinetic}

Six other parameters cannot be obtained from the particle model and are inputs, namely the nucleation time $\taun$, the size of the nucleus $\nucsize$, the bond strength $\bondE$, the equilibrium density $\rhoeq$ of the monomers, the merger efficiency $\mergeff$, and the fraction $\reactfrac$ of the monomers in the reactive conformation. They are not all independent of each other. A calculation of the nucleation rate would require the structure of the nucleus. The bond strength is a free energy that depends on interactions through the solvent and the ions, which are beyond the scope of the particle model, and the equilibrium density follows from the bond strength by Wertheim's theory.\cite{wertheim1984fluids,PaperI} The merger efficiency is expected to depend on the lifetime of a bond and thus on the bond strength as well. Finally, a calculation of $\reactfrac$ would require a flexible molecule with more than one conformation.
{}

\section{Capture by a seed in a crowded solution}\label{sec:capture}

In the growth law of paper~I the flux is related to the density at a sharp boundary. For an aggregate that is comparable in size to a molecule, however, the result depends on the position of this boundary, and a more detailed description is required. In this section we consider a fixed hard sphere of radius $\hydrad$, referred to as the seed, whose surface is covered with sites. A molecule is captured if one of its sites is within the bond range of a free site of the seed and the two sites bond, which takes place at the rate $\bondk$ for each pair of sites. We are interested in the steady-state flux $\capflux$, i.e., the number of molecules captured per unit time, when the number density of the solution is held at $\nfar$ at the distance $\rfar$ from the center of the seed. This is the problem of a partially absorbing sphere in a dense fluid.

Three descriptions of the uptake will be compared in this paper. In the growth law of paper~I, the flux at each point of the surface is a rate constant multiplied by the contact density, and the density field extends to the surface of the aggregate. In the local law, the field ends at the distance at which the molecules are captured, and the reaction acts in series with the approach to the sites. The capture law contains, in addition, corrections for the finite thickness of the layer in which the molecules are captured and for the relaxation of the fluid. (The derivations are given in Sec.~S8.)

\subsection{Local law}\label{subsec:locallaw}

In the second of these descriptions, which we refer to as the local law, the flux at each point follows the gradient of the osmotic pressure at the same point, and all molecules are captured at a single distance from the center of the seed, the capture radius $\caprad(\hydrad)$. For a given orientation, the hard core of the seed excludes the center of the molecule from a certain region. We define $\caprad$ as the radius of the sphere that would absorb diffusing molecules at the same rate as the surface of this region, averaged over the orientations. For a spherical molecule it is equal to the sum of the two radii. For the antibody it exceeds the radius of the seed by $\numSurfAMinusRMin$ to $\numSurfAMinusRMax$~nm for seeds with radii between 4 and 30~nm.

Without HI the flux density is $-\transdiff\nabla\press(\ndens)$, where $\press(\ndens)=\ndens\compress(\ndens)$ is the osmotic pressure divided by $\kT$. In the steady state the same flux passes through every sphere around the seed, and we obtain
\begin{equation}
\capflux=\frac{4\pi\transdiff\,[\press(\nfar)-\press(\ncap)]}{1/\caprad-1/\rfar}=\capcoef\,\ncap,
\label{eq::steady}
\end{equation}
where $\ncap$ is the density at the capture radius and $\capcoef$ is the capture coefficient. As in the theory of Collins and Kimball,\cite{collins1949diffusion} the latter is given by two resistances in series,
\begin{equation}
\frac{1}{\capcoef}=\frac{1}{\bondk\,\contactfn[0](\hydrad)\,\contactfactor(\ncap;\hydrad)}+\frac{1}{\kabs(\hydrad)\,\selfratio(\nfar)}.
\label{eq::locallaw}
\end{equation}
The first term is the resistance of the reaction. It contains the contact functional $\contactfn[0]$ of the antibody and the seed, which is the mean number of site pairs within the bond range per unit density in a dilute solution, and the contact factor of Eq.~\eqref{eq::contactform}, which accounts for the crowding. The second term is the resistance of the final approach to the sites, which is still present if every contact between two sites leads to capture (we refer to this case as capture on contact). The corresponding conductance in a dilute solution, $\kabs$, was determined by BD simulations of a single antibody at the seed. In the local law it is multiplied by $\selfratio$, the self-diffusion coefficient of a molecule over the bond range in the crowded solution divided by $\transdiff$. The form of Eq.~\eqref{eq::locallaw} was suggested by simulated steady states at one seed, but its parameters were determined independently of these simulations.

The local law involves four assumptions. The transport depends only on the density at the same point and at the same time, all molecules are captured at the same radius, the final approach to the sites is slowed down by the self-diffusion in the crowded fluid, and the reaction and the approach act in series at every bond rate. In the following subsections we examine these assumptions and replace those that turn out to be inaccurate.

\subsection{Collective mobility of the fluid}\label{subsec:collective}

In a crowded solution the self-diffusion of a molecule is slower than at infinite dilution because its neighbors are in the way. However, the flux toward an absorbing surface is unaffected by this slowing down. The flux is a collective motion of many molecules, and the forces between them cancel in the motion of their center of mass. Without HI each molecule moves with the mobility $\transdiff/\kT$ under the force that acts on it, and the center of mass of $N$ molecules therefore diffuses with the coefficient $\transdiff/N$ at any density. Consequently, the collective mobility at long wavelengths is the same as in a dilute solution,\cite{dhont1996introduction} and a factor for self-diffusion is absent from the flux density $-\transdiff\nabla\press$. We confirmed this result in simulations of the bulk solution, in which we followed the center of mass of the molecules. At 35 and 75~mg/mL the collective mobility at long wavelengths is $\numCapHZeroLongThirtyFiveRounded$ and $\numCapHZeroLongSeventyFiveRounded$ times that of a dilute molecule, respectively, i.e., unchanged within the statistical errors, while the self-diffusion coefficient over the bond range is reduced to $\numSurfSThirtyFiveRounded$ and $\numSurfSSeventyFiveRounded$ of its dilute value.

The final approach to the sites takes place over less than the size of a molecule and has to be considered separately. For this purpose we determined directly how fast molecules close to a site of the seed are captured in the simulations with capture on contact. Their capture rate is $\numCapQOverQZeroMin$ to $\numCapQOverQZeroMax$ times the value in a dilute solution. At 75~mg/mL it is higher than the self-diffusion ratio for all three seeds, whereas at 35~mg/mL this ratio is too close to one to allow a conclusion. We therefore assume in the following that the final approach is not slowed down by crowding at any concentration, use the dilute conductance $\kabs$, and omit the factor $\selfratio$ from Eq.~\eqref{eq::locallaw}.

\subsection{Capture zone}\label{subsec:zone}

In the local law all molecules are captured at the same distance from the center of the seed. In the simulations, however, they are captured in a layer of finite thickness, which we refer to as the capture zone. Their centers are located within 2.5~nm of the capture radius on either side (5th to 95th percentile), both in dilute and in crowded solutions and for the three sizes of the seed that we simulated. Since the density inside the zone is lowered by the capture, the molecules at its outer edge are in contact with a depleted layer instead of the equilibrium layer assumed in the local law. For capture on contact, the number of molecules at the outer edge is about $\numCapPopulationRounded$ times the number implied by the local law. This effect is beyond a local description, because the pressure of a fluid of hard bodies at a given point depends on the density within a distance of one molecular diameter.

We calculate the effect of the capture zone by dynamic density functional theory (DDFT),\cite{marconi1999dynamic} in which the antibodies are represented by hard spheres. The flux density is $-\transdiff\,\ndens\nabla\mu$ with the chemical potential $\mu=\ln\ndens+\delta\mathcal{F}_{\mathrm{ex}}/\delta\ndens+\beta V$ (divided by $\kT$), where $\mathcal{F}_{\mathrm{ex}}$ is the excess free energy functional of Rosenfeld.\cite{rosenfeld1989free} The seed enters through the potential $\beta V=-\ln\gfree(r)$, where $\gfree(r)$ is the fraction of the orientations of a molecule at the distance $r$ for which it does not overlap with the seed. Molecules within the distance $\zonew=2.5$~nm of the capture radius are captured at the rate $\zonek$. In the steady state the flux into a sphere of radius $r$ is equal to the capture inside this sphere,
\begin{equation}
4\pi r^{2}\transdiff\,\ndens(r)\,\frac{d\mu}{dr}=\int_{0}^{r}4\pi r'^{2}\,\zonek(r')\,\ndens(r')\,dr',
\label{eq::ddft}
\end{equation}
with $\ndens(\rfar)=\nfar$. The rate $\zonek$ is chosen such that the capture rate of a single molecule at an isolated seed agrees with the BD simulations, without any adjustment to a crowded solution.

The result is expressed by the zone factor $\zonefac$, which we define as the flux with the capture zone divided by the flux of Eq.~\eqref{eq::steady} for capture at the radius $\caprad$ in the same fluid of hard spheres (without the self-diffusion factor). We use this ratio instead of the flux itself because the hard spheres reproduce the packing of the antibodies but not their number density. For capture on contact, $\zonefac$ is between $\numCapFAbsMin$ and $\numCapFAbsMax$ at 35 and 75~mg/mL. The reduction is largest for the smallest seed and the higher concentration.

\subsection{Memory of the crowded fluid}\label{subsec:memory}

In DDFT it is assumed that the structure of the fluid follows the density instantaneously. Deviations from this adiabatic approximation, which are described by power functional theory,\cite{schmidt2013power} arise because a molecule that moves through a crowded solution has to wait until its neighbors rearrange. This delay increases the resistance of transport by a contribution that we refer to as the memory resistance. Like the slowing down of self-diffusion, it results from the motion of the molecules relative to their neighbors. In a collective flux, however, the neighbors move along at long wavelengths, and the delay vanishes. It appears only at shorter wavelengths, at which neighbors move relative to one another.

\begin{figure}[!htbp]
\centering
\figorpending{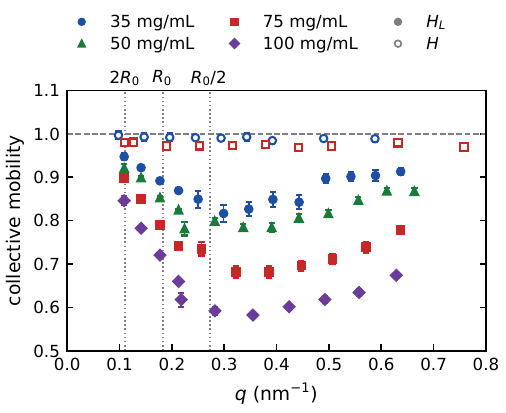}
\caption{\label{fig::hl}Collective mobility of the bulk antibody solution relative to that of a dilute molecule as a function of the wavevector $q$. Filled symbols are the zero-frequency mobility $\HL(q)$, and open symbols are the short-time mobility $\Hs(q)$. The filled symbols up to $q=\numHLExactQEndMax$~nm$^{-1}$ were obtained in larger boxes after the predictions of Sec.~\ref{subsec:advance} had been compared with the simulations, and were not used in these predictions. Dotted lines mark $q=\pi/\caprad$ for the three seeds of Sec.~\ref{subsec:steady}.}
\end{figure}

The delay can be determined from the relaxation of density fluctuations in the bulk solution. In its absence, a fluctuation with the wavevector $q$ decays at the rate $\transdiff q^{2}/S(q)$, where $S(q)$ is the static structure factor. In our simulations the decay is slower, and we describe it by the zero-frequency collective mobility $\HL(q)=S(q)/[\transdiff q^{2}\tau(q)]$, where $\tau(q)$ is the time integral of the normalized intermediate scattering function.\cite{zwanzig1961memory} In the limit of long wavelengths $\HL=1$, as discussed above. Figure~\ref{fig::hl} shows that $\HL$ has a minimum at wavelengths comparable to the size of the molecule, which decreases from $\numHLExactMinThirtyFiveRounded$ at 35~mg/mL to $\numHLExactMinHundredRounded$ at 100~mg/mL. The short-time mobility (open symbols) is close to one at all wavevectors. In BD without HI it is exactly one, because at short times each molecule diffuses independently of its neighbors,\cite{dhont1996introduction} and the small deviations are due to rejected trial moves (Sec.~S8).

The steady flux into the seed can be regarded as a superposition of currents with many wavelengths. If each of them is dissipated with the mobility of the bulk solution at its wavevector, the resistance of transport to the seed increases by the factor $1+\memresbulk$ with
\begin{equation}
\memresbulk(\caprad)=\frac{2\caprad}{\pi}\int_{0}^{\infty}\left[\frac{\sin(q\caprad)}{q\caprad}\right]^{2}\left[\frac{1}{\HL(q)}-1\right]dq.
\label{eq::memres}
\end{equation}
The main contribution comes from wavelengths longer than about $2\caprad$. For a small seed this includes shorter wavelengths, at which $\HL$ is lower, and the effect is larger. For the seeds that we simulated, $\memresbulk$ varies between $\numCapEpsBulkDoubleThirtyFiveRounded$ for the largest seed at 35~mg/mL and $\numCapEpsBulkHalfSeventyFiveRounded$ for the smallest seed at 75~mg/mL (Table~\ref{tab::capinputs}). Since the solution is depleted close to the seed, the memory resistance should be evaluated at the density at this position. For this purpose we assume that it is proportional to the density, $\memres=\memresbulk\bar{\ndens}/\nfar$, where $\bar{\ndens}$ is the density obtained from the local law between $\caprad$ and $2\caprad$, averaged with the weight $1/r^{2}$. In Eq.~\eqref{eq::steady}, $1/\caprad$ is then replaced by $(1+\memres)/\caprad$.

Several approximations are involved in this estimate. Equation~\eqref{eq::memres} describes the linear response of a uniform fluid, whereas the density changes strongly within a few nanometers of the seed. The assumed proportionality to the density is also approximate, since the memory term of the bulk solution increases with a fitted exponent of about $\numMemExponentRounded$ between 35 and 100~mg/mL. In addition, the longest wavelengths are beyond the resolution of the simulations, and we interpolate $\HL$ linearly between the value of one at $q=0$ and the first wavevector used, $q=\numHLPredFirstQMin$ to $\numHLPredFirstQMax$~nm$^{-1}$. The memory resistance is therefore the least certain part of the capture law, and we examine it further in Sec.~\ref{subsec:memoryterm}.

\subsection{Intermediate bond rates}\label{subsec:intermediate}

As mentioned above, the accessibility varies strongly from site to site, and so does the ratio of the two resistances. With increasing bond rate the capture becomes limited by the approach first at the sites where the approach is slowest compared with the reaction, while at the other sites it is still limited by the reaction. A formula with a single resistance for the reaction and a single resistance for the approach fails to describe this behavior. Let us divide the configurations in which a molecule can react into groups $i$, each of which is formed by one site of the seed and one site of the antibody in a certain range of orientations, with the conductances $\kr_{i}$ of the reaction and $\ka_{i}$ of the approach. If the groups act in parallel,
\begin{equation}
\capcoef=\sum_{i}\frac{\kr_{i}\ka_{i}}{\kr_{i}+\ka_{i}}\le\frac{\kr\ka}{\kr+\ka},
\label{eq::seriesbound}
\end{equation}
where $\kr=\sum_{i}\kr_{i}$ and $\ka=\sum_{i}\ka_{i}$. The right-hand side is the series expression of Eq.~\eqref{eq::locallaw}. It is exact if the capture is limited either by the reaction or by the approach, or if the ratio $\ka_{i}/\kr_{i}$ is the same for all groups, and it is an upper bound in all other cases. For an antibody and a seed of radius $\hcdiam$ in a dilute solution, the rate obtained from the BD simulations is only about $\numSurfDilOverSeriesMinRounded$ times the series expression when the two resistances are equal. The differences between the sites and between the orientations of the antibody explain only a part of this deviation (Sec.~S8). We therefore use the simulated rate $\kdil(\hydrad;\bondk)$ of an isolated antibody instead of the series expression to determine the rate $\zonek$ of the capture zone at each bond rate. In this way the deviation from the series expression is included exactly in the dilute limit. At the intermediate bond rates used in our simulations the zone factor is then $\numCapFIntMin$ to $\numCapFIntMax$ at 35 and 75~mg/mL.

\subsection{Capture law}\label{subsec:corrected}

Combining these corrections, we obtain the capture law
\begin{align}
\Jcorr&=\zonefac\,\capflux_{\mathrm{m}},\nonumber\\
\capflux_{\mathrm{m}}&=\frac{4\pi\transdiff\,[\press(\nfar)-\press(\ncap)]}{(1+\memres)/\caprad-1/\rfar}=\capcoef\,\ncap,\nonumber\\
\frac{1}{\capcoef}&=\frac{1}{\bondk\,\contactfn[0]\,\contactfactor(\ncap;\hydrad)}+\frac{1}{\kabs}.
\label{eq::corrected}
\end{align}
The flux $\capflux_{\mathrm{m}}$ is given by Eqs.~\eqref{eq::steady} and~\eqref{eq::locallaw} without the self-diffusion factor and with the memory resistance. The zone factor $\zonefac$ accounts for the finite thickness of the capture zone and, through $\zonek$, for the deviation from the series expression at intermediate bond rates. The product neglects a term in which the two corrections act together (Sec.~\ref{sec:limitations}). In the following we denote the flux of the local law by $\Jloc$.

If the capture is limited by the reaction, the density at the capture radius is equal to the density $\nfar$ of the solution, the molecules in the zone are at equilibrium, and the corrections vanish. The flux is then given by
\begin{equation}
\capflux=\bondk\,\contactfn[0]\,\contactfactor(\nfar;\hydrad)\,\nfar,
\label{eq::reactionlimit}
\end{equation}
with corrections of the order of the Damk\"ohler number $\bondk\contactfn[0]\contactfactor/(4\pi\transdiff\caprad)$. In this limit the uptake is independent of the transport.

\subsection{Inputs of the capture law}\label{sec:inputs}

\begin{table*}[!htbp]
\caption{\label{tab::capinputs}Inputs of the capture law, Eq.~\eqref{eq::corrected}. Three values in a row refer to seeds with radii of $\hydrad[0]/2$, $\hydrad[0]$, and $2\hydrad[0]$, where $\hydrad[0]=\hcdiam$. Errors are standard errors.}
\begin{ruledtabular}
\begin{tabular}{@{}>{\raggedright\arraybackslash}p{0.12\linewidth}>{\raggedright\arraybackslash}p{0.41\linewidth}>{\raggedright\arraybackslash}p{0.43\linewidth}@{}}
Input & Source & Value\\
\hline
\multicolumn{3}{@{}l}{\emph{From the hard core, the sites and the friction of one molecule}}\\
$\caprad(\hydrad)$ & Capture radius: capacitance of the region from which the seed excludes the center of the molecule & $\numSurfAHalf$, $\numSurfAZero$, $\numSurfADouble$~nm ($\pm\numSurfARZeroSe$)\\
$\contactfn[0](\hydrad)$ & Contact functional of the molecule and the seed, integrated over the poses of the hard core & $\numSurfCHalf$, $\numSurfCZero$, $\numSurfCDouble$~nm$^{3}$\\
$\kabs(\hydrad)$ & Conductance of the final approach, from Brownian dynamics of one molecule & $\numSurfKAbsHalf$, $\numSurfKAbsZero$, $\numSurfKAbsDouble$~nm$^{3}$\,ns$^{-1}$\\
$\kdil(\hydrad;\bondk)$ & Rate of capture of one molecule, from the same Brownian dynamics & Curve against $\bondk$\\
$\gfree(r)$ & Fraction of the orientations that do not overlap the seed & 0.05 to 0.95 over $r-\hydrad=\numCapGZeroFiveHalf$--$\numCapGZeroNinetyFiveHalf$, $\numCapGZeroFiveZero$--$\numCapGZeroNinetyFiveZero$, $\numCapGZeroFiveDouble$--$\numCapGZeroNinetyFiveDouble$~nm\\
$\dmayer$, $\dftpack$ & Diameter and packing fraction of the hard spheres of the density functional calculation & $\numCapSigmaTwo$~nm; $\numCapEtaThirtyFive$, $\numCapEtaSeventyFive$ at 35, 75~mg/mL\\
\hline
\multicolumn{3}{@{}l}{\emph{From simulations with many molecules or at a seed}}\\
$\HL(q)$ & Relaxation of the bulk solution without a seed (Fig.~\ref{fig::hl}) & Minimum $\numHLExactMinThirtyFive$, $\numHLExactMinFifty$, $\numHLExactMinSeventyFive$, $\numHLExactMinHundred$ at 35, 50, 75, 100~mg/mL\\
$\memresbulk(\caprad)$ & Memory resistance, Eq.~\eqref{eq::memres} & $\numCapEpsBulkHalfThirtyFive$, $\numCapEpsBulkZeroThirtyFive$, $\numCapEpsBulkDoubleThirtyFive$ at 35~mg/mL; $\numCapEpsBulkHalfSeventyFive$, $\numCapEpsBulkZeroSeventyFive$, $\numCapEpsBulkDoubleSeventyFive$ at 75~mg/mL\\
$\zonew$ & Half-width of the capture zone, from the positions of the captured molecules & 2.5~nm\\
$\kabs(\hydrad)$ & Conductance of the final approach, from the dilute particle simulation at the seed & $\numCapKAbsEngineHalf$, $\numCapKAbsEngineZero$, $\numCapKAbsEngineDouble$~nm$^{3}$\,ns$^{-1}$\\
\end{tabular}
\end{ruledtabular}
\end{table*}

The inputs of the capture law are listed in Table~\ref{tab::capinputs}. Most of them follow from the hard core, the sites, and the friction of a single molecule. Three inputs are taken from particle simulations of the fluid or of the seed, namely the relaxation of the bulk solution, the half-width of the capture zone, and, in the comparisons of Sec.~\ref{subsec:steady}, the capture rate of the seed in a dilute solution. (The latter could also be taken from the BD simulations of a single molecule, which agree within $\numCapDiluteAgreeKAbs$\%.) None of them is fitted to the flux at a seed in a crowded solution. However, it should be noted that the law requires a simulation of the bulk solution at each concentration and cannot be evaluated from the properties of a single molecule alone.

The hard spheres of the DDFT calculation are matched to the antibody in two properties. Their diameter $\dmayer$ is chosen to reproduce the range of the direct correlation function of the dilute antibody solution, and their packing fraction $\dftpack$ to reproduce the compressibility of the solution. This packing fraction is lower than that of the hard spheres with the same second virial coefficient. The zone factor for capture on contact changes by at most $\numCapSensMaxSeventyFive$ if the diameter is varied between $\hcdiam$ and $\dmayer$ and the half-width of the zone between 2.0 and 3.0~nm (Sec.~S8).
{}
{}

\section{Comparison with particle simulations}\label{sec:comparison}

In this section we compare the model with particle simulations. We begin with the two elementary processes, i.e., the reaction of crowded particles with a surface and the association of two molecules, and then consider the uptake of antibodies by a seed, first with the growth law of paper~I and then with the capture law. All reference values are results of simulations rather than experiments.

\subsection{Crowded particles at a reactive surface}\label{subsec:reactivesurface}

\begin{figure}[!htbp]
\centering
\figorpending{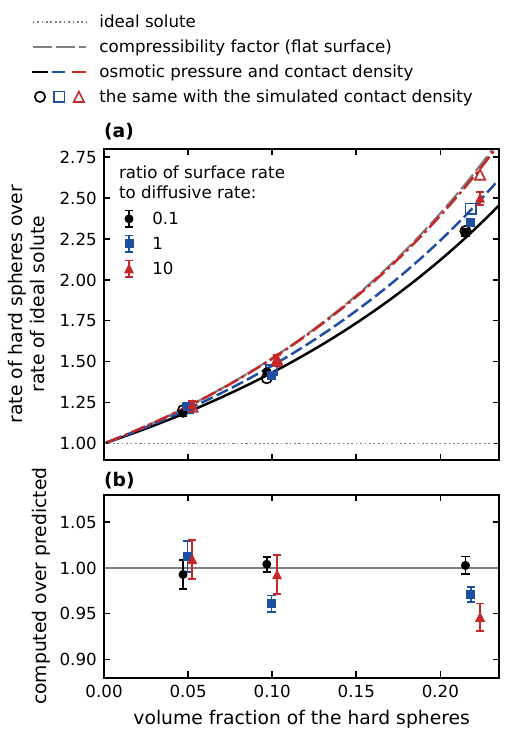}
\caption{\label{fig::particles}(a)~Steady-state rate of the reaction of hard spheres with a fixed sphere, relative to that of independent particles, as a function of the volume fraction for Damk\"ohler numbers of 0.1, 1, and 10. Filled symbols are BD simulations, and lines are obtained from the transport equation of paper~I with the contact density of hard spheres (solid, dashed, and dash-dotted for 0.1, 1, and 10). Open symbols are calculated with the simulated contact density instead. The long-dashed line is the compressibility factor. (b)~Ratio of the simulated values to the lines.}
\end{figure}

To test the role of the contact density, we performed BD simulations of hard spheres that react with a fixed sphere with a radius of two diameters. The volume fraction of the hard spheres was 0.05, 0.10, and 0.22, and the Damk\"ohler number of the surface, i.e., the ratio of the surface rate constant to the rate of diffusion, was 0.1, 1, and 10 (Sec.~S6). Figure~\ref{fig::particles}(a) shows the steady-state reaction rate relative to that of independent particles at the same mean density. In all cases the reaction is accelerated by the crowding. For a slow reaction at a volume fraction of 0.22, which corresponds to $\numCapAntibodyMass$~mg/mL for the spheres equivalent to the antibody, the rate is higher by a factor of $\numHsRatioTopRounded$.

The lines in Fig.~\ref{fig::particles}(a) were calculated without any fitted parameter from the transport equation of paper~I with the contact density of hard spheres at a sphere.\cite{boublik1970hard,mansoori1971equilibrium} For a slow reaction the fluid at the surface remains at equilibrium, and the rate is equal to the surface rate constant multiplied by the contact density. The results are in excellent agreement with the simulations, with differences of at most $\numHsDeficitReaction$\%. At a volume fraction of 0.22, for example, the calculated enhancement is $\numHsPredictionTop$, compared with $\numHsRatioTop$ in the simulations. It is important to use the contact density at the curvature of the fixed sphere here, since the value at a flat wall (the compressibility factor) would give $\numHsCompressTop$. With increasing Damk\"ohler number the flux becomes limited by the gradient of the osmotic pressure, and the enhancement approaches the compressibility factor. In this regime the simulated rates are lower than the calculated ones in three of the four cases at the two higher volume fractions, by up to about $\numHsDeficitTopTenRounded$\% [Fig.~\ref{fig::particles}(b)]. At a volume fraction of 0.22 the contact density in the absence of a reaction agrees with the value used in the calculation, and we therefore attribute the difference at this volume fraction to the perturbation of the fluid by the flux. Our simulations do not show whether it is due to the flux law or to the contact density under a flux. It has the same sign as the corrections contained in the capture law, which we have not evaluated for hard spheres.

We conclude that at a volume fraction of 0.22 the reaction rate is underestimated by more than a factor of two if the interactions of the particles are neglected. For a perfectly absorbing sphere that is large compared with the particles, Dorsaz \emph{et al.} obtained the Smoluchowski rate multiplied by the compressibility factor.\cite{dorsaz2010diffusion} The present results extend this picture to a finite reaction rate and to the curvature of a small aggregate, which is the case described by the growth law of paper~I.

\subsection{Association of two molecules}\label{subsec:twomolecules}

We next consider the association of two antibodies with the $\numSiteCount$ sites, for which we calculated the rate by BD simulations as a function of the bond rate (Sec.~S4). If the reaction is slow, the molecules sample all relative positions and orientations at equilibrium before they bond, and the rate coefficient should be equal to $\kon\contactfn$. This is confirmed by the simulations, in which the ratio of the two is $\numPairReactionLimitedFullRounded$ and $\numPairReactionLimitedHalfRounded$ for two different time steps, i.e., one within the statistical errors.

For faster reactions we compare the results with the expression of Collins and Kimball,\cite{collins1949diffusion} in which the rate $\kon\contactfn$ of the reaction acts in series with the Smoluchowski rate $K_{\mathrm{D}}$ of two spheres. With increasing bond rate, the ratio of the simulated rate to this expression decreases to a minimum of $\numPairSeriesThousandRounded$ at a bond rate of a thousand times the mean rotational diffusion coefficient $\rotdiffmean$. The expression thus overestimates the association rate by up to $\numPairSeriesOverestimate$\%. At even higher bond rates the ratio increases again and tends to $\numPairSeriesLimit$, which is close to the value of $\numPairKAbsOverKD$ for sites that bond at first contact.

The Collins--Kimball expression is exact for spheres whose surface is uniformly reactive. Two antibodies, however, must first bring one of their few sites within reach of a site of the partner, which takes longer than bringing two spheres into contact. The influence of such orientation constraints on diffusion-controlled reactions has been known for a long time.\cite{shoup1981diffusion} In addition, the sites differ in their accessibility. Of the two effects the first is more important, since the overestimate at the same bond rate decreases from $\numPairSeriesOverestimate$\% to $\numPairSeriesOwnLimitOverestimate$\% if the Smoluchowski rate is replaced by the diffusion-limited rate of the pair itself, in which the sites bond at first contact.

These results also show how the bond rate in Table~\ref{tab::parameters} should be interpreted. The effective value was obtained by equating the Collins--Kimball expression with the rate coefficient $\kcont$ for sites that bond at first contact. It corresponds to about $\numPairKeffOverDrRounded\,\rotdiffmean$, which is in the range where this expression is inaccurate. In a simulation with a reaction inside the bond range at a similar rate of $316\,\rotdiffmean$, the association rate is only about $\numPairSeriesThreeSixteenRounded$ times the expression. The effective value therefore reproduces the association rate of the pair but should be distinguished from the rate of an elementary step of bonding. Moreover, it depends strongly on the bond range and, to a lesser extent, on the choice of the sites. For three different lists of sites, one of which is that of the $\numSiteCount$ sites used here, and bond ranges between 0.5 and 2.5~nm, it varies by a factor of about $\numPairKeffSpreadDrRounded$.

\subsection{Growth of a seed according to the law of paper~I}\label{subsec:seeded}

We now turn to the capture of antibodies by a seed. In these simulations a hard sphere with the radius $\hydrad[0]=\hcdiam$ is placed at the center of a periodic box that contains antibodies at a concentration of 22, 50, or 100~mg/mL. The sites on the sphere have the areal density of a surface covered with sites in paper~I. In each MC sweep, which corresponds to $\numSeededSweepTime$~ps, a pair of sites within the bond range bonds with the probability $p$, and the captured molecule is removed. The effective bond rate of Table~\ref{tab::parameters} corresponds to $p\approx\numSeededBondProbabilityRounded\times10^{-3}$, and capture on contact to $p=1$. In a first set of simulations the radius of the seed is kept constant, and one of its $\numSeededSeedSites$ sites is removed at each capture. In a second set the volume of the seed increases by $\lunit^{3}$ at each capture, and the sites are placed again at the same density. In both sets every molecule that comes within the bond range of a site is captured ($p=1$, Sec.~S7). The growth law is nevertheless evaluated with the effective bond rate, because this value was chosen such that the model reproduces the association of molecules whose sites bond at first contact.

\begin{figure*}[!htbp]
\centering
\figorpending{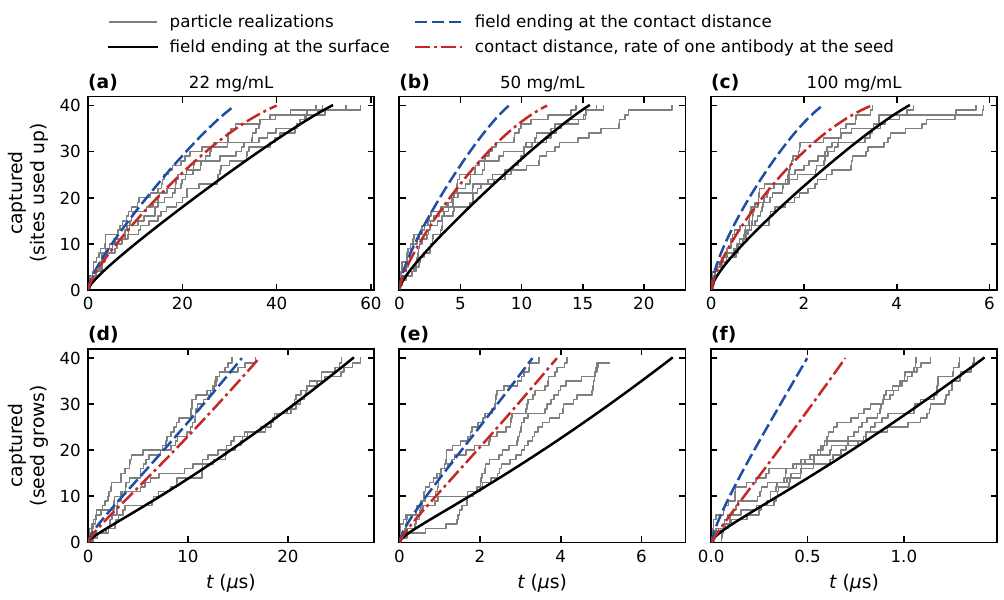}
\caption{\label{fig::seededcapture}Number of antibodies captured by a seed as a function of time at 22, 50, and 100~mg/mL. (a)--(c)~One site of the seed is removed at each capture. (d)--(f)~The seed grows by the volume of one molecule at each capture. Gray steps are the results of $\numSeededRunsPerCase$ independent simulations. Lines are calculated from the growth law of paper~I with the boundary of the density field at the surface of the seed (solid), at the contact distance (dashed), and at the contact distance with the rate determined by the capture of a single molecule (dash-dotted).}
\end{figure*}

Figure~\ref{fig::seededcapture} shows the number of captured molecules as a function of time together with the predictions of the growth law of paper~I. In this law the density field ends at the surface of the seed (solid lines). If the sites are used up [Figs.~\ref{fig::seededcapture}(a)--\ref{fig::seededcapture}(c)], the simulated captures take $\numSeededFirstATwentyTwoS$ to $\numSeededFirstSMax$ times as long as predicted, whereas a growing seed [Figs.~\ref{fig::seededcapture}(d)--\ref{fig::seededcapture}(f)] captures faster than predicted, with ratios of $\numSeededFirstSMin$ to $\numSeededFirstBHundredS$. The time dependence is also different, since in the first case the seed captures faster than predicted at first and more slowly later. At 22~mg/mL, for example, the first twenty captures take $\numSeededFirstATwentyTwoFirstS$ times and the last twenty captures $\numSeededLastSFirstATwentyTwo$ times the predicted time.

From a physical point of view it would be more reasonable to end the field at the distance at which a molecule touches the seed, since its center cannot reach the surface. With this choice (dashed lines) the simulated captures take $\numSeededContactSMin$ to $\numSeededContactSMax$ times as long as predicted. Part of this discrepancy comes from the closed form of the contact functional, which for this seed is $\numSurfCClosedOverZero$ times larger than the value calculated from the structure. However, even if the surface rate constant is reduced such that the law reproduces the capture rate of a single molecule in the BD simulations (dash-dotted lines), the simulated captures still take $\numSeededTwoBodySMin$ to $\numSeededTwoBodySMax$ times as long as predicted. In most cases the original law is thus closer to the simulations only because of a compensation of errors. If the field extends to the surface, the path of the molecules is too long and the predicted rate is lower, which offsets a part of the other deviations. None of the three versions of the growth law agrees with the simulations within three combined standard uncertainties under all conditions, as we had required beforehand.

In the last version the rate for a single molecule at the initial seed is correct, and the remaining difference is probably caused by the crowding of the solution or by the change of the seed after each capture. The crowding effects contained in the capture law appear to be too small to explain it alone. For capture on contact at a fixed seed they are below 10\%, whereas at 22~mg/mL, the lowest concentration, the simulated captures already take $\numSeededTwoBodyATwentyTwoS$ and $\numSeededTwoBodyBTwentyTwoS$ times as long as predicted in the two sets of simulations. We have not applied the capture law to a growing seed.

The predictions discussed so far assume that the aggregate is compact. We also carried out simulations in which the captured molecules remain where they were captured. In this case they form an open cluster whose free sites stay exposed, and the captures take only $\numSeededTwoBodyFTwentyTwoS$ to $\numSeededContactFHundredS$ times as long as predicted. Such a cluster thus grows several times to several tens of times faster than the growth law predicts for a compact aggregate.

\subsection{Steady uptake by a fixed seed}\label{subsec:steady}

\begin{figure*}[!htbp]
\centering
\figorpending{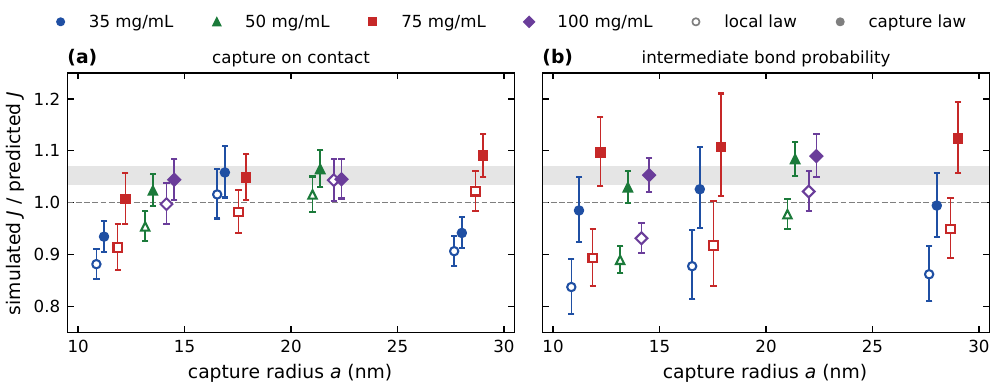}
\caption{\label{fig::capratio}Ratio of the simulated capture flux to that of the local law (open symbols) and of the capture law (filled symbols) as a function of the capture radius $\caprad$ for (a)~capture on contact and (b)~an intermediate bond probability. The results at 35 and 75~mg/mL were used to obtain the capture law, and those at 50 and 100~mg/mL were predicted before the simulations. Error bars indicate one standard uncertainty, and the shaded band is the common ratio of the predicted conditions. At 35 and 75~mg/mL the capture law is evaluated as it was derived (Sec.~S8).}
\end{figure*}

For a quantitative test of the capture law we carried out simulations in which a captured molecule is removed and inserted again far from the seed. The flux is then steady, and all sites of the seed remain free. We record the flux $\capflux$ and the density $\nfar$ far from the seed, and evaluate the theory at this density. The results are shown in Fig.~\ref{fig::capratio} for capture on contact and for an intermediate bond probability between $2\times10^{-4}$ and $10^{-3}$, at which the capture is limited by both the reaction and the approach to the sites.

\begin{table*}[!htbp]
\caption{\label{tab::ratios}Common ratio of the simulated to the calculated flux at a fixed seed for the conditions used to obtain the capture law (35 and 75~mg/mL) and for the predicted conditions (50 and 100~mg/mL). For the local law only the ratio of each set is given. The capture law contains two changes at intermediate bond rates that were made after it had been obtained and before the predictions (Sec.~S8). Errors are standard errors.}
\begin{ruledtabular}
\begin{tabular}{@{}lcccccc@{}}
 & \multicolumn{3}{c}{Conditions used to obtain the law} & \multicolumn{3}{c}{Predicted conditions}\\
 & 35~mg/mL & 75~mg/mL & Both & 50~mg/mL & 100~mg/mL & Both\\
\hline
Local law & --- & --- & $\numCapCommonLocal$ & --- & --- & $\numAdvLawPooled$\\
Capture law & $\numAdvCommonThirtyFive$ & $\numAdvCommonSeventyFive$ & $\numAdvTwelveSettled$ & $\numAdvCommonFifty$ & $\numAdvCommonHundred$ & $\numAdvPooled$\\
Capture law without memory resistance & $\numAdvNoMemThirtyFive$ & $\numAdvNoMemSeventyFive$ & $\numAdvNoMemTwelve$ & $\numAdvNoMemFifty$ & $\numAdvNoMemHundred$ & $\numAdvNoMemPooled$\\
\end{tabular}
\end{ruledtabular}
\end{table*}

\subsubsection{Conditions used to obtain the capture law}\label{subsec:obtained}

The first set of simulations, for seeds with radii of $\hydrad[0]/2$, $\hydrad[0]$, and $2\hydrad[0]$ at 35 and 75~mg/mL, was carried out before the corrections to the local law were derived. No parameter was fitted to the simulated flux, but the half-width of the capture zone and the omission of the self-diffusion factor are based on these simulations, which are therefore not an independent test. The common ratio of the simulated to the calculated flux, i.e., its average over the conditions, is about $\numCapCommonLocalRounded$ for the local law and close to one for the capture law (Table~\ref{tab::ratios}). However, if each law is multiplied by a constant factor, both of them describe these data within the statistical errors, with $\chi^{2}=\numCapChiCommonLocal$ for the local law and $\numAdvTwelveSettledChi$ for the capture law and 11 degrees of freedom. These data alone are therefore insufficient to distinguish the capture law from a local law with a constant factor.

In the reaction-limited case, which we examined at a bond probability of $1.6\times10^{-5}$, only a few molecules are captured, and the flux has a large error. We therefore calculated the capture coefficient from the number of site pairs within the bond range, which was counted in every sample. It is $\numSurfTestRatioReactionMin$ to $\numSurfTestRatioReactionMax$ times the value obtained from Eq.~\eqref{eq::reactionlimit}, and all differences are within $\numSurfTestReactionMaxAbsT$ combined standard uncertainties. In further simulations we blocked a half or three quarters of the sites of a seed with the radius $\hydrad[0]$ at 50~mg/mL. For capture on contact, the capture coefficient agrees with the local law within $\numSurfTestAvailabilityMaxAbsT$ combined standard uncertainties if the conductances are multiplied by the fraction of free sites, as is assumed for the availability in the growth law of paper~I. The flux is reduced by a smaller factor because the density at the capture radius increases.

\subsubsection{Conditions predicted in advance}\label{subsec:advance}

As a test we predicted the flux for seeds with radii of $\numAdvRadiusSmall$ and $\numAdvRadiusLarge$~nm at 50 and 100~mg/mL before the simulations were carried out. The radii are new, whereas the concentrations were included in the simulations that suggested the form of the local law. We also required beforehand that each flux agree with the prediction within three standard deviations, and that the common ratio of the simulated to the predicted flux agree with one within two standard errors.

As can be seen from the filled symbols in Fig.~\ref{fig::capratio}, the capture law describes the trends very well. The ratio of the simulated to the predicted flux varies only between $\numAdvRatioMin$ and $\numAdvRatioMax$, and after division by the common ratio the remaining deviations are statistical ($\chi^{2}=\numAdvChiCommon$ for 7 degrees of freedom). Both the dependence on the radius and that on the bond probability are thus reproduced. For the local law the agreement is clearly worse, with ratios between $\numAdvLawRatioMin$ and $\numAdvLawRatioMax$, a largest deviation of $\numAdvLawTMin$ standard deviations, and $\chi^{2}=\numAdvLawChiCommon$ after division by the common ratio. In contrast to the first set, these data clearly distinguish the two laws.

The magnitude of the flux, on the other hand, is not reproduced within the accuracy that we had required. Although all individual fluxes are within $\numAdvTMax$ standard deviations of their predictions, the common ratio in Table~\ref{tab::ratios} is $\numAdvPooledZ$ standard errors above one, and the capture law underestimates the flux by about $\numAdvPooledPercent$\%. The local law overestimates it by about the same amount, i.e., the corrections improve only the trends.

In order to find out where the additional flux originates, we evaluated the capture law after this comparison with the simulated density at a given distance from the seed as the boundary condition. With the density at 20~nm beyond the capture radius the common ratio is $\numAdvInnerTwentyRounded$, and with the density at 8~nm the law reproduces the simulated flux, with a ratio of $\numAdvInnerEightRounded$. However, the ratio does not decrease monotonically toward the seed and is above one again at 5~nm (Sec.~S7). The excess can therefore not be assigned to a particular layer of the solution, and its origin remains unclear.

\subsubsection{Role of the memory resistance}\label{subsec:memoryterm}

Since the memory resistance is the least certain part of the capture law, we also evaluated the law without it (last row of Table~\ref{tab::ratios}). This contribution lowers the calculated flux by 3\% to 5\%, which is comparable to the difference between the two sets of conditions. With it the law agrees with the first set but not with the second, whereas without it the law agrees with the second set and deviates from the first by slightly more than two standard errors. The trends are described well in both cases, since the deviations from the common ratio under the predicted conditions are also statistical without the memory resistance ($\chi^{2}=\numAdvNoMemChiCommon$ for 7 degrees of freedom). The improvement over the local law is therefore due to the capture zone, the deviation from the series expression at intermediate bond rates, and the absence of the self-diffusion factor.

The dependence on the concentration is inconclusive as well. Without the memory resistance the common ratio is close to one at 50, 75, and 100~mg/mL and 2.4 standard errors below one at 35~mg/mL. Only the most dilute solution thus favors the memory resistance, although its effect should be smallest there. We conclude that our simulations neither establish nor exclude this contribution. We keep it in Eq.~\eqref{eq::corrected} because the law was fixed in this form before the predicted conditions were simulated, whereas the conclusion that it could be omitted was drawn only after the comparison and would require an independent test.

The memory resistance may be overestimated, since it is derived from the relaxation of a uniform solution, whereas the density next to the seed changes over the size of a pair of molecules. Moreover, under the predicted conditions more than half of it comes from wavelengths at which $\HL$ is interpolated. If $\HL$ is taken from simulations of larger boxes, including their two longest wavelengths (Sec.~S8), it is reduced to $\numEpsQfirstRatioMinFifty$ to $\numEpsQfirstRatioMaxHundred$ times its value. Other evaluations of the memory resistance, among them a nonlinear form, reduce the excess of the flux but do not remove it completely, with common ratios of $\numNlEightExactRounded$ to $\numAdvMeasExpPooledRounded$ under the predicted conditions (Sec.~S7). All calculations of this subsection were carried out after the comparison with the simulations.
{}
{}

\section{Dependence on the size of the aggregate and on the concentration}\label{sec:dependence}

\begin{figure}[!htbp]
\centering
\figorpending{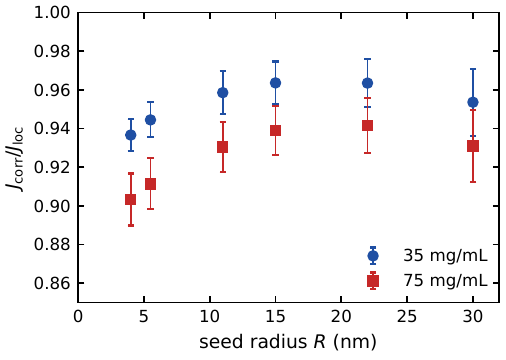}
\caption{\label{fig::correction}Ratio $\Jcorr/\Jloc$ of the flux of the capture law to that of the local law for capture on contact as a function of the radius of the seed at 35 and 75~mg/mL. The density is held at the bulk value at $\rfar=\numCapRmBox$~nm. Error bars are standard errors due to the memory resistance.}
\end{figure}

We now use the capture law to estimate under which conditions the uptake deviates from the local law. Figure~\ref{fig::correction} shows the ratio of the two fluxes for capture on contact as a function of the radius of the seed at 35 and 75~mg/mL. For radii between 4 and 30~nm the corrections lower the flux by less than 10\%. They are largest for the smallest seed with a radius of $\numCapPredRadiusMin$~nm, for which the ratio is $\numCapPredThirtyFiveRFourRounded$ at 35~mg/mL and $\numCapPredSeventyFiveRFourRounded$ at 75~mg/mL. At the intermediate bond probabilities considered above the flux is lowered by up to about 20\%, since the deviation from the series expression [Eq.~\eqref{eq::seriesbound}] contributes as well.

Between radii of $\hcdiam$ and $\numCapPredRadiusMax$~nm the ratio changes only little. With increasing radius the zone factor approaches one and the memory resistance decreases. In this calculation, however, the density is held at the same distance $\rfar$ for all seeds, which is less than twice the capture radius for the largest ones. The transport resistance, which is proportional to $1/\caprad-1/\rfar$, then decreases faster than the contribution $\memres/\caprad$ of the memory in Eq.~\eqref{eq::corrected}, and the relative effect of the memory increases. In a solution that extends to distances much larger than the seed, the corrections become smaller with increasing radius.

The dependence of the corrections on the concentration is nonmonotonic. They are larger at 75 than at 35~mg/mL for all radii, but for the two seeds of Sec.~\ref{subsec:advance} they are smaller at 100 than at 50~mg/mL, with ratios for capture on contact between $\numAdvPredAbsMin$ (smaller seed, 50~mg/mL) and $\numAdvPredAbsMax$ (larger seed, 100~mg/mL). This is the result of a partial cancellation. In the capture law the factor by which the final approach to the sites is slowed down in the local law is omitted, which increases the flux, whereas the memory resistance decreases it. Both effects grow with the concentration, but at different rates, so that their sum does not vary monotonically. For the larger seed the zone factor is also close to one. We note that all of these values are affected by the uncertainty of the memory resistance.

{}

\section{Population at the diffusion coefficient of the antibody}\label{sec:implications}

\begin{figure*}[!tp]
\centering
\figorpending{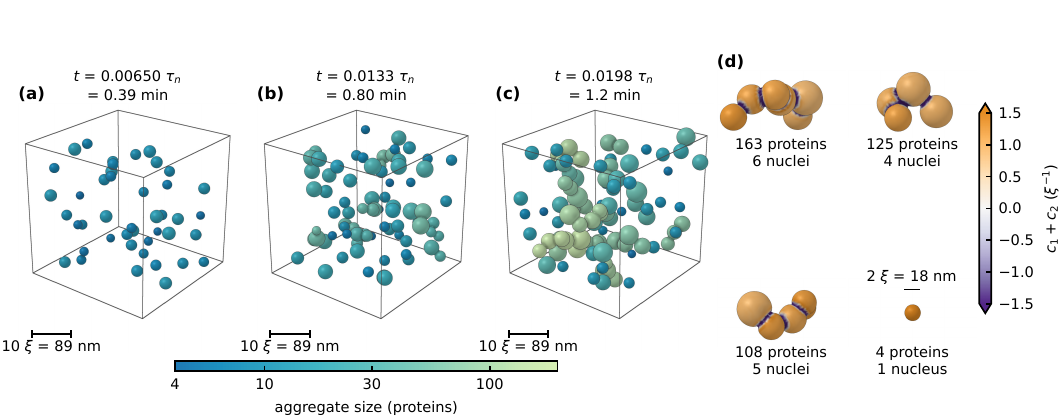}
\caption{\label{fig::antibodypop}Population of aggregates that nucleate, grow, and merge in a uniform solution, with the increased rate constants described in the text. (a)--(c)~Snapshots of the periodic box with a side of $\numAntibodyPopBoxNanometres$~nm at three times for a nucleation time of one hour, in which the aggregates are colored according to their size. (d)~Four aggregates at the last time, colored according to the sum $\princurv[1]+\princurv[2]$ of the principal curvatures, which is positive on convex surfaces and negative at the necks. The color scale is clipped at $\pm1.5\,\lunit^{-1}$.}
\end{figure*}

\begin{figure*}[!tp]
\centering
\figorpending{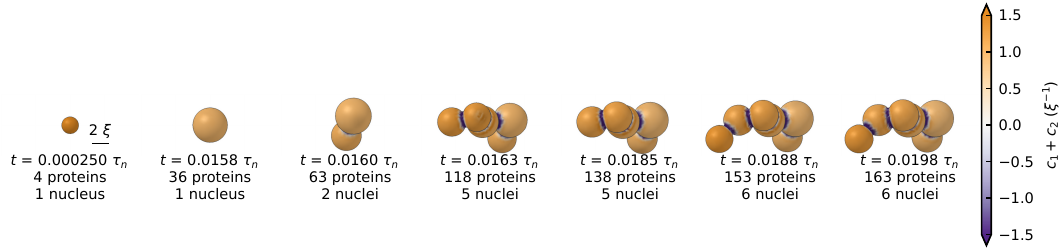}
\caption{\label{fig::antibodylineage}History of the largest aggregate of Fig.~\ref{fig::antibodypop}. The panels show it at its nucleation and before and after each merger, where the larger of the two aggregates is followed back in time. The labels give the size and the number of nuclei. All panels have the same scale, and the colors are those of Fig.~\ref{fig::antibodypop}(d).}
\end{figure*}

As an illustration we present two simulations of a population of aggregates with the model of paper~I (Sec.~S9). In the first one the monomers have the diffusion coefficient of the antibody for a nucleation time of one hour, the concentration is $\numCapAntibodyMass$~mg/mL, and the aggregates do not merge. The growth is strongly reaction limited (Sec.~S9), and the depletion of the monomers around the aggregates is negligible. The solution is therefore well mixed on this time scale, and the population follows the rate equations of nucleated polymerization with the contact density in the growth term. After $\numAntibodyPopMinutes$~min, when $\numAntibodyPopConsumedPercent$\% of the monomers have been consumed, the difference in the monomer fraction is $\numAntibodyReductionDiff$, part of which is due to the time step.\cite{PaperI}

We emphasize that the growth rate in this simulation is an assumption rather than a prediction for the antibody. It was chosen such that the growth time is the same as in a simulation of paper~I. With the bond rate of Table~\ref{tab::parameters}, this would require a value of $\numAntibodyPopProductEquivalent$ for the product $\stickyfrac\avail\reactfrac$ of the sticky fraction, the availability of the sites, and the reactive fraction. For such slow growth the uptake is reaction limited, and the corrections of the capture law change the capture coefficient of a nucleus by less than a fraction of $\numCapAntibodyBound$.

In the second simulation the aggregates also merge, and clusters of rounded lobes are formed (Figs.~\ref{fig::antibodypop} and~\ref{fig::antibodylineage}). Here the density of the monomers is taken to be uniform. This is justified, since in a test in which the monomer field was solved with a tenth of the diffusion coefficient the density at the surfaces deviated from the mean by at most a fraction of $\numWellMixedSurfaceDeviation$. Pairs of aggregates merge at the reaction-limited rate of paper~I. The sticky fraction is $\stickyfrac=0.5$, and the availability relaxes to $\feq=0.03125$. As in Sec.~V~E of paper~I, the surface rate constant is multiplied by $1/(\stickyfrac\feq)$ and the bond rate by the square of this factor to compensate for the small number of free sites. A nucleus then has the same surface rate constant as in the first simulation, although its growth rate also contains the curvature factor, which was omitted there, and two nuclei with this availability merge at the rate used for the comparison with the rate equations in paper~I. The rate constants are therefore not those of the antibody, which only determines the unit of length and thus the number of molecules in the box.

After $\numWellMixedWindowMinutes$~min, $\numWellMixedNucleations$ nuclei have formed and $\numWellMixedMergers$ mergers have taken place, and the remaining $\numWellMixedAggregates$ aggregates contain $\numAntibodyMorphSizeMin$ to $\numAntibodyMorphSizeMax$ proteins. The aggregates formed by mergers consist of nearly spherical lobes that are connected by narrow concave necks. In Figs.~\ref{fig::antibodypop}(d) and~\ref{fig::antibodylineage} the surfaces are colored according to their curvature, which influences the growth rate. At the necks the growth is slower.
{}

\section{Discussion}\label{sec:discussion}

\subsection{Uptake and association of antibodies}\label{subsec:uptake}

Our results show that the effect of crowding on the uptake of molecules by a surface is determined by the osmotic pressure and the collective mobility of the solution. The osmotic pressure drives the flux and determines the density in contact with the surface. For the hard cores of the antibody at 100~mg/mL it is $\numZFitRoundedHundred$ times that of an ideal solution, and the uptake is underestimated by up to this factor if the molecules are treated as independent. The use of the self-diffusion coefficient for the transport would also lead to an underestimate, because the mobility in the flux is that of the collective motion. In this respect the uptake from a concentrated solution differs from the reaction of a few molecules among inert crowding agents, which is slowed down by crowding if it is limited by diffusion.\cite{kim2009effect} For large, perfectly absorbing spheres our description is equivalent to the result of Dorsaz \emph{et al.}, who also observed that the rate falls below this result if the absorbing sphere is small compared with the particles.\cite{dorsaz2010diffusion} The capture law extends it to spheres that are comparable in size to a molecule and react at a finite rate through discrete sites. In this case the flux is lowered by the finite thickness of the capture zone and possibly by the slow relaxation of the fluid, although by much less than it is increased by the osmotic pressure.

The Collins--Kimball expression should be used with care for molecules that react through a few sites. It is exact if the reaction is slow or if the whole surface is equally reactive. In the other cases it is an upper bound, provided that the two limiting rates are known, and with the Smoluchowski rate as the diffusion limit it overestimates the association rate of two antibodies by up to $\numPairSeriesOverestimate$\%. We recommend that the diffusion-limited rate of the pair with its sites be used instead, which avoids most of this error. Furthermore, a bond rate that is obtained by inverting the expression, as in Table~\ref{tab::parameters}, describes only the pair for which it was determined.

For the antibody the bonding is much more uncertain than the transport. The size, the equation of state, the contact density, and the friction agree with independent calculations to within a few percent, and the capture law describes the flux at a fixed seed to within 13\% under all conditions and to within about $\numAdvPooledPercent$\% on average. In contrast, the bond rate varies by a factor of about $\numPairKeffSpreadDrRounded$ for the lists of sites and the bond ranges that we examined, and the contact functional by much more (Sec.~S4). The approximations of paper~I lead to additional errors for small aggregates, as shown by the closed form of the contact functional and by the capture times at the growing seed. The shape of the aggregate can be even more important, since a cluster in which the captured molecules do not rearrange grows several times to several tens of times faster than the growth law predicts for a compact aggregate. A quantitative prediction of the growth of antibody aggregates would therefore require a better knowledge of the arrangement of the molecules after their attachment as well as of the sites and their reaction, for example from experiments with mutants in which individual nonpolar patches are removed.

Whether transport plays a role at all depends on the fraction of the surface and of the molecules that can bond. For an aggregate of the size of a monomer, the Damk\"ohler number of growth is $\numSeededDamkohlerMonomer\,\stickyfrac\avail\reactfrac$. This estimate is based on the bond rate of Table~\ref{tab::parameters} and the closed form of the contact functional, which give the surface rate constant $\numSeededKg$~nm\,ns$^{-1}$, and on a curvature factor of two, and it should be regarded as an order of magnitude because of the uncertainty of the bond rate. Accordingly, the growth is limited by transport if the product $\stickyfrac\avail\reactfrac$ is above about $\numSeededDamkohlerUnitProduct$ and by the reaction if it is much smaller. (The Damk\"ohler number increases with the radius, so that this value is lower for larger aggregates. With the contact functional calculated from the structure it would be $\numSurfCClosedOverZero$ times higher, if the ratio found for one seed holds in general.) Since none of the three factors can be obtained from the structure, we cannot decide which of the two regimes applies to the antibody. If only a small fraction of the monomers is in the reactive conformation, the growth is reaction limited. Crowding then acts only through the contact density, and the transport corrections derived in this paper can be neglected.

The same product determines whether the aggregates grow during an encounter, which lasts for about $\numSeededEncounterTime~\mu$s for two antibody aggregates in water. During this time an aggregate of the size of a monomer binds less than one molecule if $\stickyfrac\avail\reactfrac$ is below $\numSeededEncounterUnitProductTwentyTwo$ at 22~mg/mL and below $\numSeededEncounterUnitProductHundred$ at 100~mg/mL. (Here we have used the density of the solution instead of the contact density, which underestimates the growth by a factor of up to about two at 100~mg/mL.) Well below these values the merger rate can be calculated for aggregates of constant size, as in paper~I.

It remains to be explained why the simulated flux exceeds that of the capture law. One possible reason is the relaxation of a dense fluid in a density gradient. The memory resistance was derived for a uniform solution, whereas the density next to an absorbing surface is not uniform, and the surface hinders the relative motion of two molecules. Both effects are missing from the theory, and the sign and the magnitude of their contributions are unknown.

Finally, we note that HI and electrostatic interactions are absent from the particle model. HI would change the collective mobility at long wavelengths as well as the relaxation of the fluid, and the mobility in the flux would no longer be that of a dilute molecule. Charges would change the equation of state and the contact density, and together with interactions through the solvent they determine the strength of the bonds. The present results therefore apply to hard molecules with sticky sites and should not be compared directly with aggregation experiments on NISTmAb.

{}

\subsection{Range of validity}\label{sec:limitations}

The parameters of Table~\ref{tab::parameters} apply to a rigid molecule with a single conformation, in which the motion of the Fab domains is neglected, although it changes the ranks of some of the sites. Those of the bonding also depend on the rule for the sites, whose threshold, patch radius, and bond range have yet to be determined by experiments, and on the assumption that two sites bond at first contact.

The capture law was derived for a fixed spherical seed in the steady state whose surface is covered with sites, and it averages over the angular structure of the depletion around the individual sites. It has not been tested for a growing seed, for aggregates of other shapes, or for seeds on which a part of the sites is blocked. The growth law of paper~I assumes that the aggregates are compact.

Furthermore, the zone factor and the memory resistance are combined as a product, which neglects a term in which the static structure and the memory of the fluid act together. Under the conditions considered here the zone factor is at least $\numCapFIntMin$, and the memory resistance at the density next to the seed is at most $\numAdvEpsMax$, but the neglected term is not necessarily small. In linear response about the bulk solution it increases the resistance of transport, and for capture on contact at 100~mg/mL it is $\numCrossRatioMinHundred$ to $\numCrossRatioMaxHundred$ times the memory resistance (Sec.~S8). The linear response cannot be used next to the seed, however. The nonlinear form of the memory term, which does not rely on the product, yields a slightly higher flux than the capture law and is thus closer to the simulations (Sec.~S7).

The memory resistance itself requires that the density varies slowly over the size of a pair of molecules, which is not the case in the depleted layer next to the seed. It also requires the relaxation of the bulk solution at wavelengths longer than those resolved in the simulations used for the predictions, where we had to interpolate.
{}

\section{Conclusions}\label{sec:conclusions}

We have investigated to what extent the parameters of a free-boundary model of protein aggregation can be obtained from the atomic structure of the protein, using the antibody NISTmAb as an example, and we have tested the approximations of the model by particle simulations. For a rigid molecule without charges the size, the equation of state, the contact density at a surface, and the diffusion coefficients can be calculated from the structure, and the results agree with independent calculations. In contrast, the bond rate can be calculated only for a given set of sites and a given bond range, and it varies by a factor of about $\numPairKeffSpreadDrRounded$ over the choices that we examined. The contact functional depends even more strongly on these choices. The sticky fraction and six other parameters, such as the nucleation time and the bond strength, are still needed as input.

Crowded hard particles react with a surface at a rate that is proportional to their density at contact, which more than doubles the rate at a volume fraction of 0.22. Two antibodies whose sites bond slowly associate at the bond rate multiplied by the contact functional. If diffusion contributes to the rate, it is overestimated by the expression of Collins and Kimball by up to $\numPairSeriesOverestimate$\%, mostly because the diffusion-limited rate of molecules with a few sites is lower than the Smoluchowski rate.

We have also derived a law for the capture of molecules by a small seed in a crowded solution. In the absence of HI the transport to the seed is not slowed down by the reduced self-diffusion of the crowded molecules. Compared with capture at a sharp boundary, the flux is lowered because the molecules are captured over a zone of finite thickness and, at intermediate bond rates, because the reaction and the approach to the sites do not act as two resistances in series. According to the theory it is also lowered by the slow relaxation of the fluid. The capture law, for which the relaxation of the bulk solution, the thickness of the capture zone, and the capture rate in a dilute solution were taken from simulations, describes the dependence of the flux on the radius of the seed and on the bond probability. However, the simulated flux at 50 and 100~mg/mL is about $\numAdvPooledPercent$\% higher than predicted in advance. This difference amounts to $\numAdvPooledZ$ standard errors, and its origin remains unclear. It vanishes if the memory resistance is omitted, but the law then overestimates the flux at 35~mg/mL, and our simulations leave open whether this contribution is needed.

The growth law of paper~I is not accurate for a growing seed of molecular size that captures on contact, and the capture law has not yet been tested for this case. If the captured molecules do not rearrange into a compact aggregate, the growth is much faster than predicted. For reaction-limited growth the transport corrections vanish, and the uptake is given by the bond rate, the contact functional, the contact factor, and the density. For small aggregates the contact functional should be calculated from the structure in this case, since the closed form of paper~I is $\numSurfCClosedOverZero$ times too large for a seed with a radius of one molecular diameter. Which regime applies to an antibody depends on the fraction of the surface and of the molecules that can bond, and an experimental determination of these fractions would be very helpful.
{}

\section*{Supplementary Material}
See the supplementary material for the hard core, its equation of state, and the MC simulations used to test them (Sec.~S1); the Stokes calculations and the shell-of-beads model (Sec.~S2); the rule for the sites (Sec.~S3); the contact functional and the BD simulations of two molecules (Sec.~S4); the dynamic MC simulations of many molecules (Sec.~S5); the BD simulations of hard spheres at a reactive sphere (Sec.~S6); the simulations of a seed (Sec.~S7); the derivation of the capture law (Sec.~S8); and the two populations (Sec.~S9).

\begin{acknowledgments}
This work was funded by Examorphic, Inc. AI tools (Claude, Anthropic) were used in the preparation of the code and of the manuscript. The author is responsible for the content.
\end{acknowledgments}

\section*{Author Declarations}

\subsection*{Conflict of Interest}
The author is affiliated with Examorphic, Inc., which funded this work and owns the solver.

\subsection*{Author Contributions}
Pouria A. Mistani: Conceptualization (lead); Data Curation (lead); Formal Analysis (lead); Funding Acquisition (lead); Investigation (lead); Methodology (lead); Project Administration (lead); Resources (lead); Software (lead); Validation (lead); Visualization (lead); Writing/Original Draft Preparation (lead); Writing/Review \& Editing (lead).

\section*{Data Availability}
The data that support the findings of this study are available from the corresponding author upon reasonable request. The solver is proprietary to Examorphic, Inc. and is not distributed.
{}

\bibliographystyle{aipnum4-2}
\bibliography{main}

\begin{thebibliography}{40}\makeatletter
\providecommand \@ifxundefined [1]{\@ifx{#1\undefined}
}\providecommand \@ifnum [1]{\ifnum #1\expandafter \@firstoftwo
 \else \expandafter \@secondoftwo
 \fi
}\providecommand \@ifx [1]{\ifx #1\expandafter \@firstoftwo
 \else \expandafter \@secondoftwo
 \fi
}\providecommand \natexlab [1]{#1}\providecommand \enquote  [1]{``#1''}\providecommand \bibnamefont  [1]{#1}\providecommand \bibfnamefont [1]{#1}\providecommand \citenamefont [1]{#1}\providecommand \href@noop [0]{\@secondoftwo}\providecommand \href [0]{\begingroup \@sanitize@url \@href}\providecommand \@href[1]{\@@startlink{#1}\@@href}\providecommand \@@href[1]{\endgroup#1\@@endlink}\providecommand \@sanitize@url [0]{\catcode `\\12\catcode `\$12\catcode
  `\&12\catcode `\#12\catcode `\^12\catcode `\_12\catcode `\%12\relax}\providecommand \@@startlink[1]{}\providecommand \@@endlink[0]{}\providecommand \url  [0]{\begingroup\@sanitize@url \@url }\providecommand \@url [1]{\endgroup\@href {#1}{\urlprefix }}\providecommand \urlprefix  [0]{URL }\providecommand \Eprint [0]{\href }\providecommand \doibase [0]{https://doi.org/}\providecommand \selectlanguage [0]{\@gobble}\providecommand \bibinfo  [0]{\@secondoftwo}\providecommand \bibfield  [0]{\@secondoftwo}\providecommand \translation [1]{[#1]}\providecommand \BibitemOpen [0]{}\providecommand \bibitemStop [0]{}\providecommand \bibitemNoStop [0]{.\EOS\space}\providecommand \EOS [0]{\spacefactor3000\relax}\providecommand \BibitemShut  [1]{\csname bibitem#1\endcsname}\let\auto@bib@innerbib\@empty
\bibitem [{\citenamefont {von {Smoluchowski}}(1917)}]{smoluchowski1918versuch}\BibitemOpen
  \bibfield  {author} {\bibinfo {author} {\bibfnamefont {M.}~\bibnamefont {von
  {Smoluchowski}}},\ }\href {https://doi.org/10.1515/zpch-1918-9209} {\bibfield
   {journal} {\bibinfo  {journal} {Z. Phys. Chem.}\ }\textbf {\bibinfo {volume}
  {92}},\ \bibinfo {pages} {129} (\bibinfo {year} {1917})}\BibitemShut
  {NoStop}\bibitem [{\citenamefont {Collins}\ and\ \citenamefont
  {Kimball}(1949)}]{collins1949diffusion}\BibitemOpen
  \bibfield  {author} {\bibinfo {author} {\bibfnamefont {F.~C.}\ \bibnamefont
  {Collins}}\ and\ \bibinfo {author} {\bibfnamefont {G.~E.}\ \bibnamefont
  {Kimball}},\ }\href {https://doi.org/10.1016/0095-8522(49)90023-9} {\bibfield
   {journal} {\bibinfo  {journal} {J. Colloid Sci.}\ }\textbf {\bibinfo
  {volume} {4}},\ \bibinfo {pages} {425} (\bibinfo {year} {1949})}\BibitemShut
  {NoStop}\bibitem [{\citenamefont {Berg}\ and\ \citenamefont
  {Purcell}(1977)}]{berg1977physics}\BibitemOpen
  \bibfield  {author} {\bibinfo {author} {\bibfnamefont {H.~C.}\ \bibnamefont
  {Berg}}\ and\ \bibinfo {author} {\bibfnamefont {E.~M.}\ \bibnamefont
  {Purcell}},\ }\href {https://doi.org/10.1016/S0006-3495(77)85544-6}
  {\bibfield  {journal} {\bibinfo  {journal} {Biophys. J.}\ }\textbf {\bibinfo
  {volume} {20}},\ \bibinfo {pages} {193} (\bibinfo {year} {1977})}\BibitemShut
  {NoStop}\bibitem [{\citenamefont {Dorsaz}\ \emph {et~al.}(2010)\citenamefont {Dorsaz},
  \citenamefont {De~Michele}, \citenamefont {Piazza}, \citenamefont
  {De~Los~Rios},\ and\ \citenamefont {Foffi}}]{dorsaz2010diffusion}\BibitemOpen
  \bibfield  {author} {\bibinfo {author} {\bibfnamefont {N.}~\bibnamefont
  {Dorsaz}}, \bibinfo {author} {\bibfnamefont {C.}~\bibnamefont {De~Michele}},
  \bibinfo {author} {\bibfnamefont {F.}~\bibnamefont {Piazza}}, \bibinfo
  {author} {\bibfnamefont {P.}~\bibnamefont {De~Los~Rios}},\ and\ \bibinfo
  {author} {\bibfnamefont {G.}~\bibnamefont {Foffi}},\ }\href
  {https://doi.org/10.1103/PhysRevLett.105.120601} {\bibfield  {journal}
  {\bibinfo  {journal} {Phys. Rev. Lett.}\ }\textbf {\bibinfo {volume} {105}},\
  \bibinfo {pages} {120601} (\bibinfo {year} {2010})}\BibitemShut {NoStop}\bibitem [{\citenamefont {{Shire}}, \citenamefont {{Shahrokh}},\ and\
  \citenamefont {{Liu}}(2004)}]{shire2004challenges}\BibitemOpen
  \bibfield  {author} {\bibinfo {author} {\bibfnamefont {S.~J.}\ \bibnamefont
  {{Shire}}}, \bibinfo {author} {\bibfnamefont {Z.}~\bibnamefont
  {{Shahrokh}}},\ and\ \bibinfo {author} {\bibfnamefont {J.}~\bibnamefont
  {{Liu}}},\ }\href {https://doi.org/10.1002/jps.20079} {\bibfield  {journal}
  {\bibinfo  {journal} {J. Pharm. Sci.}\ }\textbf {\bibinfo {volume} {93}},\
  \bibinfo {pages} {1390} (\bibinfo {year} {2004})}\BibitemShut {NoStop}\bibitem [{\citenamefont {{Roberts}}(2007)}]{roberts2007nonnative}\BibitemOpen
  \bibfield  {author} {\bibinfo {author} {\bibfnamefont {C.~J.}\ \bibnamefont
  {{Roberts}}},\ }\href {https://doi.org/10.1002/bit.21627} {\bibfield
  {journal} {\bibinfo  {journal} {Biotechnol. Bioeng.}\ }\textbf {\bibinfo
  {volume} {98}},\ \bibinfo {pages} {927} (\bibinfo {year} {2007})}\BibitemShut
  {NoStop}\bibitem [{\citenamefont {Mistani}(2026)}]{PaperI}\BibitemOpen
  \bibfield  {author} {\bibinfo {author} {\bibfnamefont {P.~A.}\ \bibnamefont
  {Mistani}},\ }\href@noop {} {\enquote {\bibinfo {title} {Protein aggregation
  as a free-boundary problem. {I}. {A} coarse-grained model and its limits},}\
  } (\bibinfo {year} {2026}),\ \bibinfo {note} {submitted for publication},\
  \Eprint {https://arxiv.org/abs/2609.27185} {arXiv:2609.27185} \BibitemShut
  {NoStop}\bibitem [{\citenamefont {Gallagher}\ and\ \citenamefont
  {Bergonzo}(2021)}]{Gallagher2021}\BibitemOpen
  \bibfield  {author} {\bibinfo {author} {\bibfnamefont {D.~T.}\ \bibnamefont
  {Gallagher}}\ and\ \bibinfo {author} {\bibfnamefont {C.}~\bibnamefont
  {Bergonzo}},\ }\href {https://doi.org/10.18434/mds2-2396} {\enquote {\bibinfo
  {title} {Atomic model structure of intact monoclonal antibody reference
  material 8671 ({NISTmAb})},}\ }\bibinfo {howpublished} {National Institute of
  Standards and Technology} (\bibinfo {year} {2021})\BibitemShut {NoStop}\bibitem [{\citenamefont {Bergonzo}\ and\ \citenamefont
  {Gallagher}(2021)}]{Bergonzo2021}\BibitemOpen
  \bibfield  {author} {\bibinfo {author} {\bibfnamefont {C.}~\bibnamefont
  {Bergonzo}}\ and\ \bibinfo {author} {\bibfnamefont {D.~T.}\ \bibnamefont
  {Gallagher}},\ }\href {https://doi.org/10.6028/jres.126.012} {\bibfield
  {journal} {\bibinfo  {journal} {J. Res. Natl. Inst. Stand. Technol.}\
  }\textbf {\bibinfo {volume} {126}},\ \bibinfo {pages} {126012} (\bibinfo
  {year} {2021})}\BibitemShut {NoStop}\bibitem [{\citenamefont {Perkins}(1986)}]{Perkins1986}\BibitemOpen
  \bibfield  {author} {\bibinfo {author} {\bibfnamefont {S.~J.}\ \bibnamefont
  {Perkins}},\ }\href {https://doi.org/10.1111/j.1432-1033.1986.tb09653.x}
  {\bibfield  {journal} {\bibinfo  {journal} {Eur. J. Biochem.}\ }\textbf
  {\bibinfo {volume} {157}},\ \bibinfo {pages} {169} (\bibinfo {year}
  {1986})}\BibitemShut {NoStop}\bibitem [{\citenamefont {Bondi}(1964)}]{Bondi1964}\BibitemOpen
  \bibfield  {author} {\bibinfo {author} {\bibfnamefont {A.}~\bibnamefont
  {Bondi}},\ }\href {https://doi.org/10.1021/j100785a001} {\bibfield  {journal}
  {\bibinfo  {journal} {J. Phys. Chem.}\ }\textbf {\bibinfo {volume} {68}},\
  \bibinfo {pages} {441} (\bibinfo {year} {1964})}\BibitemShut {NoStop}\bibitem [{\citenamefont {Aragon}\ and\ \citenamefont
  {Hahn}(2006)}]{Aragon2006}\BibitemOpen
  \bibfield  {author} {\bibinfo {author} {\bibfnamefont {S.}~\bibnamefont
  {Aragon}}\ and\ \bibinfo {author} {\bibfnamefont {D.~K.}\ \bibnamefont
  {Hahn}},\ }\href {https://doi.org/10.1529/biophysj.105.078188} {\bibfield
  {journal} {\bibinfo  {journal} {Biophys. J.}\ }\textbf {\bibinfo {volume}
  {91}},\ \bibinfo {pages} {1591} (\bibinfo {year} {2006})}\BibitemShut
  {NoStop}\bibitem [{\citenamefont {Lee}\ and\ \citenamefont {Richards}(1971)}]{Lee1971}\BibitemOpen
  \bibfield  {author} {\bibinfo {author} {\bibfnamefont {B.}~\bibnamefont
  {Lee}}\ and\ \bibinfo {author} {\bibfnamefont {F.~M.}\ \bibnamefont
  {Richards}},\ }\href {https://doi.org/10.1016/0022-2836(71)90324-X}
  {\bibfield  {journal} {\bibinfo  {journal} {J. Mol. Biol.}\ }\textbf
  {\bibinfo {volume} {55}},\ \bibinfo {pages} {379} (\bibinfo {year}
  {1971})}\BibitemShut {NoStop}\bibitem [{\citenamefont {Northrup}, \citenamefont {Allison},\ and\
  \citenamefont {McCammon}(1984)}]{northrup1984brownian}\BibitemOpen
  \bibfield  {author} {\bibinfo {author} {\bibfnamefont {S.~H.}\ \bibnamefont
  {Northrup}}, \bibinfo {author} {\bibfnamefont {S.~A.}\ \bibnamefont
  {Allison}},\ and\ \bibinfo {author} {\bibfnamefont {J.~A.}\ \bibnamefont
  {McCammon}},\ }\href {https://doi.org/10.1063/1.446900} {\bibfield  {journal}
  {\bibinfo  {journal} {J. Chem. Phys.}\ }\textbf {\bibinfo {volume} {80}},\
  \bibinfo {pages} {1517} (\bibinfo {year} {1984})}\BibitemShut {NoStop}\bibitem [{\citenamefont {Anderson}, \citenamefont {Irrgang},\ and\
  \citenamefont {Glotzer}(2016)}]{Anderson2016}\BibitemOpen
  \bibfield  {author} {\bibinfo {author} {\bibfnamefont {J.~A.}\ \bibnamefont
  {Anderson}}, \bibinfo {author} {\bibfnamefont {M.~E.}\ \bibnamefont
  {Irrgang}},\ and\ \bibinfo {author} {\bibfnamefont {S.~C.}\ \bibnamefont
  {Glotzer}},\ }\href {https://doi.org/10.1016/j.cpc.2016.02.024} {\bibfield
  {journal} {\bibinfo  {journal} {Comput. Phys. Commun.}\ }\textbf {\bibinfo
  {volume} {204}},\ \bibinfo {pages} {21} (\bibinfo {year} {2016})}\BibitemShut
  {NoStop}\bibitem [{\citenamefont {Anderson}, \citenamefont {Glaser},\ and\
  \citenamefont {Glotzer}(2020)}]{Anderson2020}\BibitemOpen
  \bibfield  {author} {\bibinfo {author} {\bibfnamefont {J.~A.}\ \bibnamefont
  {Anderson}}, \bibinfo {author} {\bibfnamefont {J.}~\bibnamefont {Glaser}},\
  and\ \bibinfo {author} {\bibfnamefont {S.~C.}\ \bibnamefont {Glotzer}},\
  }\href {https://doi.org/10.1016/j.commatsci.2019.109363} {\bibfield
  {journal} {\bibinfo  {journal} {Comput. Mater. Sci.}\ }\textbf {\bibinfo
  {volume} {173}},\ \bibinfo {pages} {109363} (\bibinfo {year}
  {2020})}\BibitemShut {NoStop}\bibitem [{\citenamefont {Cichocki}\ and\ \citenamefont
  {Hinsen}(1990)}]{Cichocki1990}\BibitemOpen
  \bibfield  {author} {\bibinfo {author} {\bibfnamefont {B.}~\bibnamefont
  {Cichocki}}\ and\ \bibinfo {author} {\bibfnamefont {K.}~\bibnamefont
  {Hinsen}},\ }\href {https://doi.org/10.1016/0378-4371(90)90068-4} {\bibfield
  {journal} {\bibinfo  {journal} {Physica A}\ }\textbf {\bibinfo {volume}
  {166}},\ \bibinfo {pages} {473} (\bibinfo {year} {1990})}\BibitemShut
  {NoStop}\bibitem [{\citenamefont {Sanz}\ and\ \citenamefont
  {Marenduzzo}(2010)}]{Sanz2010}\BibitemOpen
  \bibfield  {author} {\bibinfo {author} {\bibfnamefont {E.}~\bibnamefont
  {Sanz}}\ and\ \bibinfo {author} {\bibfnamefont {D.}~\bibnamefont
  {Marenduzzo}},\ }\href {https://doi.org/10.1063/1.3414827} {\bibfield
  {journal} {\bibinfo  {journal} {J. Chem. Phys.}\ }\textbf {\bibinfo {volume}
  {132}},\ \bibinfo {pages} {194102} (\bibinfo {year} {2010})}\BibitemShut
  {NoStop}\bibitem [{\citenamefont {Eppenga}\ and\ \citenamefont
  {Frenkel}(1984)}]{Eppenga1984}\BibitemOpen
  \bibfield  {author} {\bibinfo {author} {\bibfnamefont {R.}~\bibnamefont
  {Eppenga}}\ and\ \bibinfo {author} {\bibfnamefont {D.}~\bibnamefont
  {Frenkel}},\ }\href {https://doi.org/10.1080/00268978400101951} {\bibfield
  {journal} {\bibinfo  {journal} {Mol. Phys.}\ }\textbf {\bibinfo {volume}
  {52}},\ \bibinfo {pages} {1303} (\bibinfo {year} {1984})}\BibitemShut
  {NoStop}\bibitem [{\citenamefont {Allen}(2006)}]{Allen2006}\BibitemOpen
  \bibfield  {author} {\bibinfo {author} {\bibfnamefont {M.~P.}\ \bibnamefont
  {Allen}},\ }\href {https://doi.org/10.1063/1.2202352} {\bibfield  {journal}
  {\bibinfo  {journal} {J. Chem. Phys.}\ }\textbf {\bibinfo {volume} {124}},\
  \bibinfo {pages} {214103} (\bibinfo {year} {2006})}\BibitemShut {NoStop}\bibitem [{\citenamefont {{de Miguel}}\ and\ \citenamefont
  {Jackson}(2006)}]{deMiguel2006}\BibitemOpen
  \bibfield  {author} {\bibinfo {author} {\bibfnamefont {E.}~\bibnamefont {{de
  Miguel}}}\ and\ \bibinfo {author} {\bibfnamefont {G.}~\bibnamefont
  {Jackson}},\ }\href {https://doi.org/10.1063/1.2363381} {\bibfield  {journal}
  {\bibinfo  {journal} {J. Chem. Phys.}\ }\textbf {\bibinfo {volume} {125}},\
  \bibinfo {pages} {164109} (\bibinfo {year} {2006})}\BibitemShut {NoStop}\bibitem [{\citenamefont {Henderson}, \citenamefont {Blum},\ and\ \citenamefont
  {Lebowitz}(1979)}]{henderson1979exact}\BibitemOpen
  \bibfield  {author} {\bibinfo {author} {\bibfnamefont {D.}~\bibnamefont
  {Henderson}}, \bibinfo {author} {\bibfnamefont {L.}~\bibnamefont {Blum}},\
  and\ \bibinfo {author} {\bibfnamefont {J.~L.}\ \bibnamefont {Lebowitz}},\
  }\href {https://doi.org/10.1016/S0022-0728(79)80459-3} {\bibfield  {journal}
  {\bibinfo  {journal} {J. Electroanal. Chem. Interfacial Electrochem.}\
  }\textbf {\bibinfo {volume} {102}},\ \bibinfo {pages} {315} (\bibinfo {year}
  {1979})}\BibitemShut {NoStop}\bibitem [{\citenamefont {Harnau}\ and\ \citenamefont
  {Dietrich}(2002)}]{Harnau2002}\BibitemOpen
  \bibfield  {author} {\bibinfo {author} {\bibfnamefont {L.}~\bibnamefont
  {Harnau}}\ and\ \bibinfo {author} {\bibfnamefont {S.}~\bibnamefont
  {Dietrich}},\ }\href {https://doi.org/10.1103/PhysRevE.65.021505} {\bibfield
  {journal} {\bibinfo  {journal} {Phys. Rev. E}\ }\textbf {\bibinfo {volume}
  {65}},\ \bibinfo {pages} {021505} (\bibinfo {year} {2002})}\BibitemShut
  {NoStop}\bibitem [{\citenamefont {Holovko}\ and\ \citenamefont {{di
  Caprio}}(2015)}]{Holovko2015}\BibitemOpen
  \bibfield  {author} {\bibinfo {author} {\bibfnamefont {M.}~\bibnamefont
  {Holovko}}\ and\ \bibinfo {author} {\bibfnamefont {D.}~\bibnamefont {{di
  Caprio}}},\ }\href {https://doi.org/10.1063/1.4905239} {\bibfield  {journal}
  {\bibinfo  {journal} {J. Chem. Phys.}\ }\textbf {\bibinfo {volume} {142}},\
  \bibinfo {pages} {014705} (\bibinfo {year} {2015})}\BibitemShut {NoStop}\bibitem [{\citenamefont {Carnahan}\ and\ \citenamefont
  {Starling}(1969)}]{Carnahan1969}\BibitemOpen
  \bibfield  {author} {\bibinfo {author} {\bibfnamefont {N.~F.}\ \bibnamefont
  {Carnahan}}\ and\ \bibinfo {author} {\bibfnamefont {K.~E.}\ \bibnamefont
  {Starling}},\ }\href {https://doi.org/10.1063/1.1672048} {\bibfield
  {journal} {\bibinfo  {journal} {J. Chem. Phys.}\ }\textbf {\bibinfo {volume}
  {51}},\ \bibinfo {pages} {635} (\bibinfo {year} {1969})}\BibitemShut
  {NoStop}\bibitem [{\citenamefont {Santos}, \citenamefont {Yuste},\ and\ \citenamefont
  {{L{\'o}pez de Haro}}(2002)}]{Santos2002}\BibitemOpen
  \bibfield  {author} {\bibinfo {author} {\bibfnamefont {A.}~\bibnamefont
  {Santos}}, \bibinfo {author} {\bibfnamefont {S.~B.}\ \bibnamefont {Yuste}},\
  and\ \bibinfo {author} {\bibfnamefont {M.}~\bibnamefont {{L{\'o}pez de
  Haro}}},\ }\href {https://doi.org/10.1063/1.1502247} {\bibfield  {journal}
  {\bibinfo  {journal} {J. Chem. Phys.}\ }\textbf {\bibinfo {volume} {117}},\
  \bibinfo {pages} {5785} (\bibinfo {year} {2002})}\BibitemShut {NoStop}\bibitem [{\citenamefont {Hasimoto}(1959)}]{Hasimoto1959}\BibitemOpen
  \bibfield  {author} {\bibinfo {author} {\bibfnamefont {H.}~\bibnamefont
  {Hasimoto}},\ }\href {https://doi.org/10.1017/S0022112059000222} {\bibfield
  {journal} {\bibinfo  {journal} {J. Fluid Mech.}\ }\textbf {\bibinfo {volume}
  {5}},\ \bibinfo {pages} {317} (\bibinfo {year} {1959})}\BibitemShut {NoStop}\bibitem [{\citenamefont {Carrasco}\ and\ \citenamefont {{Garc{\'\i}a de la
  Torre}}(1999)}]{Carrasco1999}\BibitemOpen
  \bibfield  {author} {\bibinfo {author} {\bibfnamefont {B.}~\bibnamefont
  {Carrasco}}\ and\ \bibinfo {author} {\bibfnamefont {J.}~\bibnamefont
  {{Garc{\'\i}a de la Torre}}},\ }\href
  {https://doi.org/10.1016/S0006-3495(99)77457-6} {\bibfield  {journal}
  {\bibinfo  {journal} {Biophys. J.}\ }\textbf {\bibinfo {volume} {76}},\
  \bibinfo {pages} {3044} (\bibinfo {year} {1999})}\BibitemShut {NoStop}\bibitem [{\citenamefont {{Garc{\'\i}a de la Torre}}, \citenamefont {Huertas},\
  and\ \citenamefont {Carrasco}(2000)}]{GarciadelaTorre2000}\BibitemOpen
  \bibfield  {author} {\bibinfo {author} {\bibfnamefont {J.}~\bibnamefont
  {{Garc{\'\i}a de la Torre}}}, \bibinfo {author} {\bibfnamefont {M.~L.}\
  \bibnamefont {Huertas}},\ and\ \bibinfo {author} {\bibfnamefont
  {B.}~\bibnamefont {Carrasco}},\ }\href
  {https://doi.org/10.1016/S0006-3495(00)76630-6} {\bibfield  {journal}
  {\bibinfo  {journal} {Biophys. J.}\ }\textbf {\bibinfo {volume} {78}},\
  \bibinfo {pages} {719} (\bibinfo {year} {2000})}\BibitemShut {NoStop}\bibitem [{\citenamefont {Drisko}\ \emph {et~al.}(2024)\citenamefont {Drisko},
  \citenamefont {Bhattarai}, \citenamefont {Fennell}, \citenamefont {Stocker},
  \citenamefont {Vardeman},\ and\ \citenamefont {Gezelter}}]{Drisko2024}\BibitemOpen
  \bibfield  {author} {\bibinfo {author} {\bibfnamefont {C.~R.}\ \bibnamefont
  {Drisko}}, \bibinfo {author} {\bibfnamefont {H.}~\bibnamefont {Bhattarai}},
  \bibinfo {author} {\bibfnamefont {C.~J.}\ \bibnamefont {Fennell}}, \bibinfo
  {author} {\bibfnamefont {K.~M.}\ \bibnamefont {Stocker}}, \bibinfo {author}
  {\bibfnamefont {C.~F.}\ \bibnamefont {Vardeman}, \bibfnamefont {II}},\ and\
  \bibinfo {author} {\bibfnamefont {J.~D.}\ \bibnamefont {Gezelter}},\ }\href
  {https://doi.org/10.21105/joss.07004} {\bibfield  {journal} {\bibinfo
  {journal} {J. Open Source Softw.}\ }\textbf {\bibinfo {volume} {9}},\
  \bibinfo {pages} {7004} (\bibinfo {year} {2024})}\BibitemShut {NoStop}\bibitem [{\citenamefont {{Wertheim}}(1984)}]{wertheim1984fluids}\BibitemOpen
  \bibfield  {author} {\bibinfo {author} {\bibfnamefont {M.~S.}\ \bibnamefont
  {{Wertheim}}},\ }\href {https://doi.org/10.1007/BF01017362} {\bibfield
  {journal} {\bibinfo  {journal} {J. Stat. Phys.}\ }\textbf {\bibinfo {volume}
  {35}},\ \bibinfo {pages} {19} (\bibinfo {year} {1984})}\BibitemShut {NoStop}\bibitem [{\citenamefont {Dhont}(1996)}]{dhont1996introduction}\BibitemOpen
  \bibfield  {author} {\bibinfo {author} {\bibfnamefont {J.~K.~G.}\
  \bibnamefont {Dhont}},\ }\href@noop {} {\emph {\bibinfo {title} {An
  Introduction to Dynamics of Colloids}}},\ \bibinfo {series} {Studies in
  Interface Science}, Vol.~\bibinfo {volume} {2}\ (\bibinfo  {publisher}
  {Elsevier},\ \bibinfo {address} {Amsterdam},\ \bibinfo {year}
  {1996})\BibitemShut {NoStop}\bibitem [{\citenamefont {Marconi}\ and\ \citenamefont
  {Tarazona}(1999)}]{marconi1999dynamic}\BibitemOpen
  \bibfield  {author} {\bibinfo {author} {\bibfnamefont {U.~M.~B.}\
  \bibnamefont {Marconi}}\ and\ \bibinfo {author} {\bibfnamefont
  {P.}~\bibnamefont {Tarazona}},\ }\href {https://doi.org/10.1063/1.478705}
  {\bibfield  {journal} {\bibinfo  {journal} {J. Chem. Phys.}\ }\textbf
  {\bibinfo {volume} {110}},\ \bibinfo {pages} {8032} (\bibinfo {year}
  {1999})}\BibitemShut {NoStop}\bibitem [{\citenamefont {Rosenfeld}(1989)}]{rosenfeld1989free}\BibitemOpen
  \bibfield  {author} {\bibinfo {author} {\bibfnamefont {Y.}~\bibnamefont
  {Rosenfeld}},\ }\href {https://doi.org/10.1103/PhysRevLett.63.980} {\bibfield
   {journal} {\bibinfo  {journal} {Phys. Rev. Lett.}\ }\textbf {\bibinfo
  {volume} {63}},\ \bibinfo {pages} {980} (\bibinfo {year} {1989})}\BibitemShut
  {NoStop}\bibitem [{\citenamefont {Schmidt}\ and\ \citenamefont
  {Brader}(2013)}]{schmidt2013power}\BibitemOpen
  \bibfield  {author} {\bibinfo {author} {\bibfnamefont {M.}~\bibnamefont
  {Schmidt}}\ and\ \bibinfo {author} {\bibfnamefont {J.~M.}\ \bibnamefont
  {Brader}},\ }\href {https://doi.org/10.1063/1.4807586} {\bibfield  {journal}
  {\bibinfo  {journal} {J. Chem. Phys.}\ }\textbf {\bibinfo {volume} {138}},\
  \bibinfo {pages} {214101} (\bibinfo {year} {2013})}\BibitemShut {NoStop}\bibitem [{\citenamefont {Zwanzig}(1961)}]{zwanzig1961memory}\BibitemOpen
  \bibfield  {author} {\bibinfo {author} {\bibfnamefont {R.}~\bibnamefont
  {Zwanzig}},\ }\href {https://doi.org/10.1103/PhysRev.124.983} {\bibfield
  {journal} {\bibinfo  {journal} {Phys. Rev.}\ }\textbf {\bibinfo {volume}
  {124}},\ \bibinfo {pages} {983} (\bibinfo {year} {1961})}\BibitemShut
  {NoStop}\bibitem [{\citenamefont {Boubl{\'\i}k}(1970)}]{boublik1970hard}\BibitemOpen
  \bibfield  {author} {\bibinfo {author} {\bibfnamefont {T.}~\bibnamefont
  {Boubl{\'\i}k}},\ }\href {https://doi.org/10.1063/1.1673824} {\bibfield
  {journal} {\bibinfo  {journal} {J. Chem. Phys.}\ }\textbf {\bibinfo {volume}
  {53}},\ \bibinfo {pages} {471} (\bibinfo {year} {1970})}\BibitemShut
  {NoStop}\bibitem [{\citenamefont {Mansoori}\ \emph {et~al.}(1971)\citenamefont
  {Mansoori}, \citenamefont {Carnahan}, \citenamefont {Starling},\ and\
  \citenamefont {Leland}}]{mansoori1971equilibrium}\BibitemOpen
  \bibfield  {author} {\bibinfo {author} {\bibfnamefont {G.~A.}\ \bibnamefont
  {Mansoori}}, \bibinfo {author} {\bibfnamefont {N.~F.}\ \bibnamefont
  {Carnahan}}, \bibinfo {author} {\bibfnamefont {K.~E.}\ \bibnamefont
  {Starling}},\ and\ \bibinfo {author} {\bibfnamefont {T.~W.}\ \bibnamefont
  {Leland}},\ }\href {https://doi.org/10.1063/1.1675048} {\bibfield  {journal}
  {\bibinfo  {journal} {J. Chem. Phys.}\ }\textbf {\bibinfo {volume} {54}},\
  \bibinfo {pages} {1523} (\bibinfo {year} {1971})}\BibitemShut {NoStop}\bibitem [{\citenamefont {Shoup}, \citenamefont {Lipari},\ and\ \citenamefont
  {Szabo}(1981)}]{shoup1981diffusion}\BibitemOpen
  \bibfield  {author} {\bibinfo {author} {\bibfnamefont {D.}~\bibnamefont
  {Shoup}}, \bibinfo {author} {\bibfnamefont {G.}~\bibnamefont {Lipari}},\ and\
  \bibinfo {author} {\bibfnamefont {A.}~\bibnamefont {Szabo}},\ }\href
  {https://doi.org/10.1016/S0006-3495(81)84759-5} {\bibfield  {journal}
  {\bibinfo  {journal} {Biophys. J.}\ }\textbf {\bibinfo {volume} {36}},\
  \bibinfo {pages} {697} (\bibinfo {year} {1981})}\BibitemShut {NoStop}\bibitem [{\citenamefont {Kim}\ and\ \citenamefont
  {Yethiraj}(2009)}]{kim2009effect}\BibitemOpen
  \bibfield  {author} {\bibinfo {author} {\bibfnamefont {J.~S.}\ \bibnamefont
  {Kim}}\ and\ \bibinfo {author} {\bibfnamefont {A.}~\bibnamefont {Yethiraj}},\
  }\href {https://doi.org/10.1016/j.bpj.2008.11.030} {\bibfield  {journal}
  {\bibinfo  {journal} {Biophys. J.}\ }\textbf {\bibinfo {volume} {96}},\
  \bibinfo {pages} {1333} (\bibinfo {year} {2009})}\BibitemShut {NoStop}\end{thebibliography}

\end{document}